\documentclass{aa}  
\let\linenumbers\relax   

\usepackage{graphicx}
\usepackage{txfonts}
\usepackage{lipsum}
\usepackage{subcaption}         
\usepackage{lscape}             
\usepackage{placeins}           

\usepackage{hyperref}

\usepackage{orcidlink}

\usepackage{xcolor}
\newcommand{\gaia}{\textit{Gaia}}

\newcommand{\gbp}{G_\mathrm{BP}}
\newcommand{\grp}{G_\mathrm{RP}}

\begin{document}

\title{Optically dark or optically missed?}

\subtitle{\gaia\ DR4 constraints on infrared- and radio-selected nuclear transients}

%
%
%

\author{
Joysankar Majumdar\,\orcidlink{0009-0008-3960-1213}\inst{1}\corrauth{jmajumdar@astrouw.edu.pl}
\and {\L}ukasz Wyrzykowski\,\orcidlink{0000-0002-9658-6151}\inst{1,2,3}
\and Mariusz Gromadzki\,\orcidlink{0000-0002-1650-1518}\inst{1}
}

\institute{Astronomical Observatory, University of Warsaw, Al. Ujazdowskie 4, 00-478, Warsaw, Poland
\and
Astrophysics Division, National Centre for Nuclear Research, Pasteura 7,02-093 Warsaw, Poland
\and
National Observatory of Athens, IAASARS, Ioannou Metaxa and Vasileos Pavlou GR-15236 Athens, Greece
}

\date{Received December 5, 2026}

 
  \abstract
{Many nuclear transients selected through mid-infrared dust echoes or radio brightening have no reported optical counterpart. Were these flares hidden by dust or did the optical surveys of 2014-2020 miss them?}
{We test whether these events had optical flares using the full epoch data of \gaia\ DR4.} 
{We searched the DR4 epoch photometry of 319 infrared-, radio- and coronal-line-selected nuclei for flares and measured their colours, timescales, epoch BP/RP spectra, and their positions relative to the host photocentre from the epoch astrometry.}
{Nineteen of 87 infrared-selected nuclei without a reported counterpart show an optical flare that precedes the infrared onset by a median of 50\,d. Two more flares accompany a radio transient and a coronal-line emitter. The flares reached $M_G=-16.5$ to $-21.3$, and three quarters of them peaked fainter than $G=18.5$. Their colours are redder than those of unreddened tidal disruption events, and six flare spectra show H$\alpha$ emission that varied with the flare. In 20 of the 21 flares, the flaring source lies within 25\,mas of the host photocentre and the two best-measured events lie within a projected distance of 3\,pc of it.}
{For a large part of these samples, optically dark describes the depth and coverage of the optical surveys rather than obscuration. The DR4 epoch astrometry locates nuclear transients of 2014-2020 relative to their host nuclei with a precision of a few parsecs.}


\maketitle


\section{Introduction}

Optical time-domain surveys have discovered most of the known tidal disruption events (TDEs), in which a star is torn apart by a supermassive black hole \citep{2021ApJ...908....4V,2021ARA&A..59...21G,2023ApJ...942....9H,2023ApJ...955L...6Y}. Dust in the nuclear environment of the host absorbs part of the ultraviolet and optical emission of such flares and re-radiates it in the mid-infrared (MIR), producing echoes that lag the optical light curve by several months \citep{2016MNRAS.458..575L,2016ApJ...829...19V,2016ApJ...828L..14J,2021SSRv..217...63V}. Systematic searches of the light curves from the Wide-field Infrared Survey Explorer (WISE; \citealt{2010AJ....140.1868W}) and its reactivation mission (NEOWISE-R; \citealt{2014ApJ...792...30M}) have therefore selected nuclear transients directly in the infrared (IR), independently of any optical detection \citep{2021ApJS..252...32J,2024ApJ...961..211M,2025A&A...695A.228N}. Most of these IR-selected events have no reported optical counterpart and several have been interpreted as dust-obscured TDEs \citep{2018Sci...361..482M,2020MNRAS.498.2167K,2024ApJ...961..211M,2023ApJ...959L..19D}. Radio surveys also have revealed a comparable population of nuclear transients without known optical flares \citep{2020ApJ...905...74N,2022ApJ...929..184S,2022ApJ...938...43Z,2024ApJ...973..104D,2025ApJS..277...50K,2025ApJ...987..170C,2025ApJ...982..163S}.

The absence of an optical counterpart may indicate that the flare was obscured but it may equally reflect a flare that was fainter than the survey limits or that occurred when no sufficiently deep survey was observing. Many infrared flares in the samples above began between 2014 and 2018. In these years the optical surveys covering most of the sky with a cadence of days, the All-Sky Automated Survey for Supernovae (ASAS-SN; \citealt{2014ApJ...788...48S,2017PASP..129j4502K}) and the Asteroid Terrestrial-impact Last Alert System (ATLAS; \citealt{2018PASP..130f4505T}), reached $V\approx17$ and $c/o\approx19.5$\,mag, respectively, while the \gaia\ Science Alerts \citep{2021A&A...652A..76H} and, from 2018, the Zwicky Transient Facility (ZTF; \citealt{2019PASP..131a8002B}) went deeper, but faint flares remained difficult to identify against the bright host nuclei. Few nuclear transients fainter than about 19\,mag were therefore reported. Distinguishing between the two possibilities requires optical light curves that reach $G\approx20$-21\,mag and cover the years preceding the infrared onset.

\gaia\ \citep{2016A&A...595A...1G} scanned the entire sky between 2014 and 2020, observing each source in about 70 field-of-view transits in the $G$ band and with the BP and RP spectrophotometers, while measuring its position along the scan direction. \gaia\ data have previously been used to identify nuclear transients through the alert stream \citep{2018MNRAS.481..307K,2021A&A...652A..76H}. \gaia\ DR4 provides, for the first time, the full epoch photometry, low-resolution spectra and astrometry for all sources \citep{2026GaiaDR4_summary}. The epoch astrometry is particularly valuable for nuclear transients, because it locates a varying source relative to the photocentre of its host with a precision of a few milliarcseconds, more than an order of magnitude better than the positions of transients measured in ground-based difference images. In this paper, we use these data to test whether infrared- and radio-selected nuclear transients without reported optical counterparts were accompanied by optical flares, and to characterise their colours, timescales and positions relative to the host nuclei. Sect.~\ref{sec:data} describes the samples and data, Sect.~\ref{sec:methods} the detection of the flares and the measurement of their colours, temperatures, positions and timescales, and Sect.~\ref{sec:results} the results. We discuss their implications in Sect.~\ref{sec:discussion}, and present the light curves, spectra and astrometry of the individual flares in Appendix~\ref{app:objects}.

\section{Sample and data}
\label{sec:data}

The MIR-selected sample contains 177 nuclei drawn from three catalogues (Table~\ref{tab:sample}). From Flaires \citep{2025A&A...695A.228N} we selected 115 flares whose MIR excess began between 2014 and 2020. For 95 of them, no Transient Name Server (TNS) transient or catalogued active galactic nucleus (AGN) (Milliquas v8; \citealt{2023OJAp....6E..49F}) lies within $3\arcsec$ of the nucleus. We refer to these as optically dark. The label means only that no optical counterpart had been reported, which is the property we test. The other 20 Flaires events coincide with a TNS transient or a known AGN. We added all 18 TDE candidates of the WISE Transient Pipeline (WTP) \citep{2024ApJ...961..211M}, whose estimated disruption dates also lie between 2014 and 2020, and 44 outbursts from the Mid-infrared Outbursts in Nearby Galaxies (MIRONG) sample \citep{2021ApJS..252...32J}, for which no onset dates are tabulated.

\begin{table}
\caption{Input samples and \gaia\ DR4 coverage.}
\label{tab:sample}
\centering
\small
\setlength{\tabcolsep}{4pt}
\begin{tabular}{lcccccc}
\hline\hline
Sample & $N$ & $N_\mathrm{Gaia}$ & $N_{\ge5}$ & $N_\mathrm{dark}$ & $N_\mathrm{an}$ & $N_\mathrm{fl}$ \\
\hline
Flaires & 115 & 114 & 105 & 95 & 82 & 18 \\
WTP & 18 & 18 & 9 & 15 & 5 & 1 \\
MIRONG & 44 & 44 & 35 & \ldots & 35 & 0 \\
Radio & 102 & 77 & 65 & 94 & 57 & 1 \\
ECLE & 40 & 40 & 37 & 2 & 2 & 1 \\
\hline
Total & 319 & 293 & 251 & & & 21 \\
\hline
\end{tabular}
\tablefoot{$N$ is the number of targets, $N_\mathrm{Gaia}$ the number with a \gaia\ DR4 source within 3\arcsec, $N_{\ge5}$ the number with at least five \gaia\ visits, and $N_\mathrm{dark}$ the number without a reported optical counterpart. $N_\mathrm{an}$ is the number of objects analysed for an optical flare, namely the optically dark Flaires and WTP objects with at least eight visits and at least two visits between 400\,d before and 200\,d after the infrared onset, all MIRONG objects with at least five visits, and the optically dark radio sources with at least five visits. For the ECLEs, $N_\mathrm{dark}$ counts the variable ECLEs whose infrared outburst falls within the DR4 time span without a reported optical flare. $N_\mathrm{fl}$ is the number of analysed objects with a \gaia\ flare.}
\end{table}

The radio-selected sample contains 102 nuclei. Most come from comparisons of the VLA Sky Survey (VLASS) with the NRAO VLA Sky Survey (NVSS) and the Faint Images of the Radio Sky at Twenty-centimeters survey (FIRST; \citealt{2020ApJ...905...74N,2022ApJ...938...43Z,2025ApJS..277...50K}), from the search for transients with inverted spectra in VLASS and the VLITE Commensal Sky Survey (VCSS; \citealt{2025ApJ...987..170C}), and from the pilot survey of the Variables and Slow Transients survey (VAST; \citealt{2024ApJ...973..104D}). We also included the radio-selected TDEs with optical flares of \citet{2025ApJ...982..163S}, VT~J1548+2208 \citep{2022ApJ...929..184S}, and the optical TDE ASASSN-15oi, whose radio emission appeared years after the optical peak \citep{2016MNRAS.463.3813H,2021NatAs...5..491H}. Several of these sources are AGN with known radio variability and serve as a reference for the behaviour of active nuclei in the \gaia\ DR4 data.

The Extreme Coronal Line Emitter (ECLE) sample contains 40 nuclei \citep{2008ApJ...678L..13K,2012ApJ...749..115W,2013ApJ...774...46Y,2024MNRAS.528.7076C,2024MNRAS.535.1095C}. These are the variable and non-variable ECLEs from the Sloan Digital Sky Survey (SDSS; \citealt{2000AJ....120.1579Y}), from the Baryon Oscillation Spectroscopic Survey (BOSS; \citealt{2025MNRAS.539..231C}) and from the Dark Energy Spectroscopic Instrument (DESI; \citealt{2026MNRAS.549ag887C}), together with transients that developed coronal lines, such as AT~2017gge \citep{2022MNRAS.517...76O}, AT~2018dyk \citep{2019ApJ...883...31F,2025MNRAS.540..871C}, AT~2019avd \citep{2021A&A...647A...9M}, ASASSN-18jd (AT~2018bcb; \citealt{2020MNRAS.494.2538N}) and AT~2021acak \citep{2023RAA....23b5012L}. As a control sample we use five optical TDEs contained in these samples that peaked within the DR4 time span and were analysed in the same way as the optically dark flares, namely AT~2019azh \citep{2021MNRAS.500.1673H} and ASASSN-15oi \citep{2016MNRAS.463.3813H} from the radio sample, AT~2019qiz \citep{2020MNRAS.499..482N} and AT~2017gge \citep{2022MNRAS.517...76O} from the ECLE sample, and AT~2018gn \citep{2024ApJ...966..136W} from the WTP sample.

For every \gaia\ DR4 source within 3\arcsec\ of each target, we retrieved the epoch $G$, $\gbp$ and $\grp$ photometry, the per-CCD $G$-band photometry, the epoch along-scan (AL) astrometry and the epoch BP/RP spectra, covering MJD 56863-58868. All data were taken from the public DR4 release, the epoch photometry from the \gaia\ DR4 bulk-download files\footnote{\url{https://cdn.gea.esac.esa.int/?prefix=Gaia/gdr4/}} and the other epoch products from the \gaia\ archive\footnote{\url{https://gea.esac.esa.int/archive/}}. The source closest to the catalogued position was taken as the nucleus. Of the 319 targets, 293 have a \gaia\ source within 3\arcsec\ and 251 have at least five visits, where a visit groups transits separated by less than four days. Epoch fluxes were converted to Vega magnitudes with the zero points of 25.624 ($G$), 25.331 ($\gbp$) and 24.775 ($\grp$) used for the magnitudes of the DR4 epoch photometry. As recommended for DR4, we added in quadrature to each epoch flux uncertainty the magnitude-dependent term published with the release to account for uncalibrated systematics \citep{2026Evans_DR4phot}. At the magnitudes of our nuclei these terms increase the median uncertainties by factors of 1.07 in $G$, 2.4 in $\gbp$ and 2.2 in $\grp$. For the infrared-selected objects, $W1$ and $W2$ photometry within 3\arcsec\ from the AllWISE multi-epoch and NEOWISE-R single-exposure catalogues was obtained through the Black Hole Target and Observation Manager (BHTOM; \citealt{2024lsst.confE...4W,2025RMxAC..59..167M}) and averaged within each six-monthly visit. For the radio-selected object we use the radio flux densities compiled by \citet{2025ApJS..277...50K}, including those from VLASS \citep{2020PASP..132c5001L}.

Throughout, we adopt a flat $\Lambda$CDM cosmology with the parameters of \citet{2020A&A...641A...6P}, $H_0=67.7$\,km\,s$^{-1}$\,Mpc$^{-1}$ and $\Omega_\mathrm{m}=0.31$. Peak luminosities are given as $\nu L_\nu=4\pi d_L^2\,\nu f_\nu$ at the pivot frequency of the DR4 $G$ band ($\lambda=621.4$\,nm), where $f_\nu$ is the host-subtracted flux density of the brightest flare visit corrected for Galactic extinction and $d_L$ is the luminosity distance.

\section{Methods}
\label{sec:methods}

\subsection{Flare detection}

For each nucleus we computed the median and the normalised median absolute deviation of the visit-averaged $G$-band fluxes. A target was flagged when at least two visits exceeded the median by more than five times this scatter and by more than 10\% of the median flux, or when a single visit comprising several transits exceeded it by more than eight times the scatter. Because the flux recorded in the \gaia\ window for an extended host depends on the scan angle, we repeated the screening after referencing each transit to transits from other visits obtained within 15\degr\ of the same scan angle. The two screenings flagged 45 targets (43 \gaia\ sources) in total. We then inspected the light curves of the flagged targets in all three bands and as a function of scan angle, and accepted a flare when the $G$-band excess rises or declines coherently over several visits and cannot be attributed to scan-angle effects, including flares for which \gaia\ sampled only the decline. Three weak excursions affecting one or two visits were rejected. Because the WISE epochs were known during this inspection, the timing analysis in Sect.~\ref{sec:timing} relies solely on the output of the automated screening. For each accepted flare we searched for earlier optical detections in the references linked to SIMBAD \citep{2000A&AS..143....9W} objects within 3\arcsec, in full-text searches of the NASA Astrophysics Data System, in TNS, in the \gaia\ alerts, and in the ZTF alert stream through the ALeRCE broker \citep{2021AJ....161..242F}.

\subsection{Colours and temperatures}
\label{sec:colmeth}

For each transit we subtracted the median flux of the quiescent transits observed within 20\degr\ of the same scan angle, separately in $G$, $\gbp$ and $\grp$, and averaged the resulting excess fluxes per visit. The BP and RP windows ($3.5\times2.1$\,arcsec$^2$) occasionally include flux from neighbouring sources. We therefore discarded BP or RP transits whose excess deviated by more than $4\sigma$ from the range $-0.5$ to $2.5$ times the simultaneous $G$-band excess, which comfortably encloses the ratios expected for blackbodies between 3000 and $10^5$\,K at $z\le0.2$ (0.19-1.36). A redshifted blackbody was fitted to the weighted mean excess of all visits brighter than half the peak, using the DR4 passbands and AB zero points (25.719 in $G$, 25.323 in $\gbp$ and 25.128 in $\grp$; \citealt{2026Evans_DR4phot,2026Montegriffo_DR4XP}), the Galactic reddening of \citet{1998ApJ...500..525S} as recalibrated by \citet{2011ApJ...737..103S}, and the extinction curve of \citet{1999PASP..111...63F}. The reddening was applied to the blackbody spectrum before its integration over the passbands. DR4 also provides extinction coefficients $k_m=A_m/A_0$ for the $G$, $\gbp$ and $\grp$ bands, given as polynomials in the intrinsic colour or effective temperature and in $A_0$, the extinction at 550\,nm \citep{2018A&A...614A..19D}. They were derived by integrating Kurucz stellar spectra of 3500-10\,000\,K, reddened with the extinction law of \citet{2019ApJ...886..108F}, over the DR4 passbands. They are valid only for $-0.04<(\gbp-\grp)_0<2.4$, and their accuracy is limited mainly by the choice of extinction law and reference spectra rather than by the 2-4\% fitting error. Since the flare spectra are neither stellar nor confined to this temperature range, we did not use these coefficients. Because the extinction coefficient in a broad band depends on the source spectrum, the direct integration of the reddened model through the passbands is equivalent for spectra within their range of validity and remains applicable outside it. Any extinction in the host would make the intrinsic spectrum hotter than the fitted one, and three broad optical bands constrain hot spectra only weakly from above. We therefore quote only the 90\% lower limit on the temperature $T$, defined by $\Delta\chi^2=2.71$ after scaling the uncertainties to $\chi^2_\mathrm{min}=1$ where $\chi^2_\mathrm{min}>1$. Limits that coincide with the 3000\,K boundary of the fitting grid are regarded as unconstrained.

We obtained independent constraints on $T$ from the epoch BP/RP spectra. Each epoch spectrum consists of about 60 partially calibrated samples in pseudo-wavelength, and the instrumental response differs between CCD rows, fields of view, window classes and gates, and changes with time. We therefore modelled the spectra with the forward-modelling approach of DR4 \citep{2026GaiaDR4_summary,2026DeAngeli_DR4XP}, as implemented in GaiaXPy v3.0.0 \citep{2026zndo..24749625R}. The source spectrum at the time $t$ of a transit was written as $S(\lambda,t)=S_\mathrm{h}(\lambda)+a(t)\,S_\mathrm{f}(\lambda)$, where $S_\mathrm{h}$ is the constant spectrum of the host and $S_\mathrm{f}$ that of the flare. The weight $a(t)$ is the $G$-band excess flux of the flare interpolated between visits, normalised to unity at peak and set to zero outside the flare, so that the flare spectrum is constrained by all transits obtained during the flare in proportion to its brightness. This assumes that the shape of the flare spectrum does not change during the flare. Both spectra were expanded in the B-spline bases of the DR4 mean BP and RP spectra (51 and 55 functions). For each transit, the model was propagated through the DR4 internal instrument model of the corresponding CCD row, field of view, window class, gate and epoch, taken from the PhotPipe calibration library released with DR4. All coefficients were then fitted to the samples of all transits in a single weighted linear least-squares solution. We excluded BP or RP spectra whose flux is rejected in the DR4 epoch photometry, because their windows are contaminated, and spectra with a reduced $\chi^2$ more than 25 times the median of the source, which removed at most seven spectra per source. The fits use 40-352 BP and RP epoch spectra per source and reach reduced $\chi^2$ values of 1.1-6.3. For non-variable sources, a fit with only the host component reproduces the DR4 mean spectra to within 7\%. Because the host is a separate component of the model, the flare spectrum is free of host light at any scan angle, and adding terms that depend on the scan angle to the host model did not reduce the $\chi^2$ of the five sources tested. The coefficients of both components were converted to absolute fluxes between 336 and 1020\,nm at 1\,nm spacing with the DR4 external calibration (smooth basis, including the input correction; \citealt{2026Montegriffo_DR4XP}), and the covariance of the flare spectrum was propagated by drawing 2000 realisations of its coefficients. A reddened, redshifted blackbody was fitted to the flare spectrum between 400 and 950\,nm using this full covariance, excluding samples within 20\,nm of redshifted H$\alpha$, and we again quote the 90\% lower limit on $T$, with the uncertainties scaled to $\chi^2_\mathrm{min}=1$ where $\chi^2_\mathrm{min}>1$. The archive epoch spectra do not include the along-scan centring of each transit, which GaiaXPy therefore sets to its nominal value. To test for emission lines, we integrated the flare spectrum above the fitted blackbody within 20\,nm of redshifted H$\alpha$, with the uncertainty from the full covariance, and repeated the measurement in 40\,nm windows away from strong lines to obtain the empirical noise distribution of each spectrum.

Temperatures derived from three broad optical bands sample the Rayleigh-Jeans side of a hot spectrum and are systematically lower than those obtained from ultraviolet data. We therefore compare the flares only with optical TDEs in our sample analysed in the same manner. For AT~2019azh, our excess colour of $\gbp-\grp=0.24\pm0.03$ is consistent with the contemporaneous ZTF difference photometry ($g-r\approx0.0$ between MJD 58570 and 58600).

\subsection{Astrometric offsets}

For each transit we averaged the AL centroids \citep{2021A&A...649A...2L} of the astrometric field CCDs from the DR4 astrometric processing \citep{2026Hernandez_DR4astrom} and modelled them as
\begin{equation}
w = h(\psi) + f(t)\,(\Delta\alpha^*\sin\psi + \Delta\delta\cos\psi),
\end{equation}
where $\psi$ is the scan position angle, $h(\psi)$ consists of a constant and the first and second harmonics in $\psi$, which account for the static position and the scan-angle-dependent photocentre of the host, and $f(t)$ is the fraction of the $G$-band flux contributed by the flare in the corresponding visit. A linear least-squares fit with $4\sigma$ clipping yields $(\Delta\alpha^*,\Delta\delta)$, the position of the flaring source relative to the quiescent photocentre. Uncertainties were scaled by the reduced $\chi^2$ where it exceeded unity. Because the offset is constrained by all transits in which the flare contributes to the flux, its precision is set by the fraction of the flux contributed by the flare and by the number of such transits, rather than by the extent of the host. We assess the significance of each offset with $\chi^2=\boldsymbol{d}^\mathrm{T}\mathsf{C}^{-1}\boldsymbol{d}$ for two degrees of freedom, where $\boldsymbol{d}=(\Delta\alpha^*,\Delta\delta)$ and $\mathsf{C}$ is its covariance matrix. Because the quiescent photocentre measured within a \gaia\ window can differ from the dynamical centre of an asymmetric host, we use known nuclear transients analysed in the same way to calibrate the size of this effect (Sect.~\ref{sec:astrometry}).

\subsection{Rise and decay times}

We described the excess $G$-band flux of each flare by a Gaussian rise and an exponential decay, $F=A\exp[-(t-t_\mathrm{p})^2/2\sigma^2]$ before the peak time $t_\mathrm{p}$ and $F=A\exp[-(t-t_\mathrm{p})/\tau]$ thereafter, a parametrisation commonly applied to optical TDEs \citep{2021ApJ...908....4V}. We evaluated $\chi^2$ on a grid in $t_\mathrm{p}$, $\sigma$ (3-600\,d) and $\tau$ (5-3000\,d), solving for $A$ analytically, and scaled the uncertainties so that the best fit has a reduced $\chi^2$ of unity. The 68\% intervals follow from $\Delta\chi^2=1$ on the profiles in $\sigma$ and $\tau$, and a profile that reaches the edge of the grid on one side yields a limit. We quote rest-frame half-light times, $t_{1/2,\mathrm{rise}}=\sigma\sqrt{2\ln2}/(1+z)$ and $t_{1/2,\mathrm{decay}}=\tau\ln2/(1+z)$, with a minimum uncertainty of 5\% set by the grid spacing.

\section{Results}
\label{sec:results}

\subsection{Optical counterparts}
\label{sec:timing}

\begin{figure}
\centering
\includegraphics[width=\hsize]{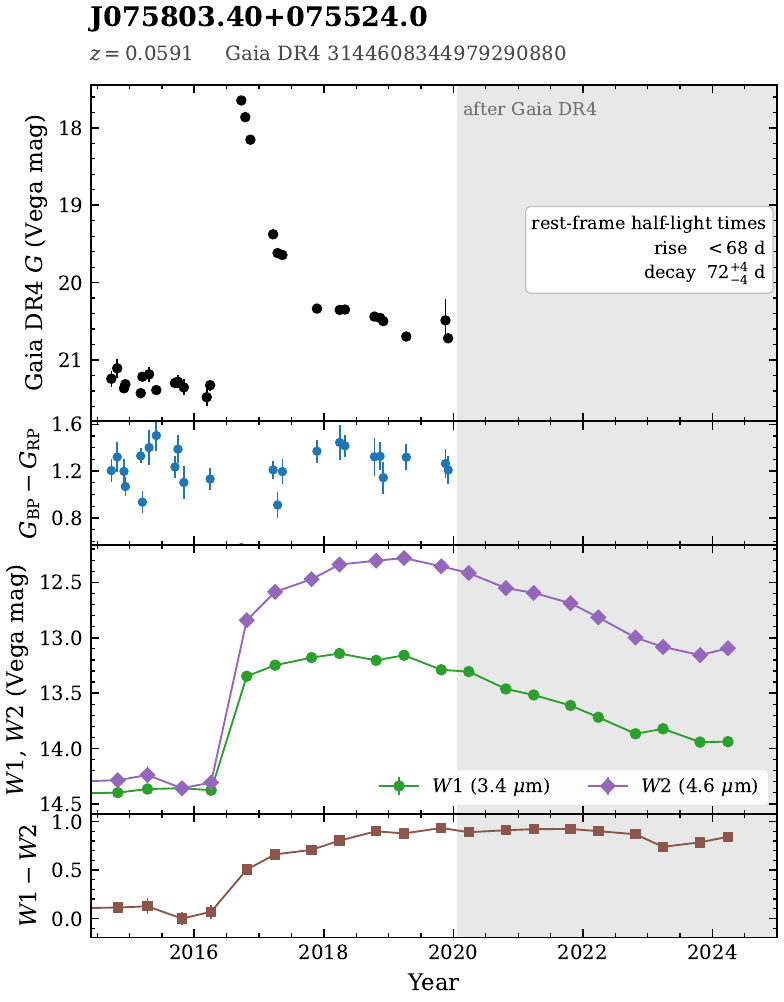}
\caption{\gaia\ DR4 light curve of J0758+0755 (1eRASS\,J075803.3+075526), one of the optically dark flares. The upper panel shows the $G$-band magnitude of the nuclear source per visit, the second panel its observed $\gbp-\grp$ colour, the third panel the AllWISE and NEOWISE-R $W1$ and $W2$ light curves, and the lower panel the $W1-W2$ colour. The shaded region marks the period after the end of the DR4 time span. The light curves of the other infrared-selected flares, and the epoch BP/RP spectra and astrometry of all 21 flares, are presented in Appendix \ref{app:objects}.}
\label{fig:example}
\end{figure}

Of the 110 optically unidentified Flaires and WTP objects with a tabulated onset, 87 have at least eight \gaia\ visits in total and at least two between 400\,d before and 200\,d after the onset. Nineteen of these 87 show a nuclear optical flare (Table~\ref{tab:flares}, Fig.~\ref{fig:example}, and Figs.~\ref{fig:app_lc} and \ref{fig:app_lc2}). Two of them have been reported before, namely the 2015 brightening of the changing-look AGN SDSS\,J1115+0544 \citep{2019ApJ...874...44Y} and the 2017 \gaia\ nuclear transient in SDSS\,J1647+3843 \citep{2018MNRAS.481..307K,2021ApJS..252...32J}. For the remaining 17 we found no report of an optical flare in the literature, in TNS or among the \gaia\ alerts. None of the 21 flares in Table~\ref{tab:flares} triggered a \gaia\ Science Alert, although the alerts were drawn from the same photometry. The \gaia\ alerts index (2014 July to 2025 January) contains no alert within 5\arcsec\ of any of them, whereas the same cross-match recovers the alerts of the known transients in our sample, such as Gaia19bvo (AT~2019azh) and Gaia19eks (AT~2019qiz). The 2017 brightening of J1647+3843 was identified in an independent search of the \gaia\ photometry by \citet{2018MNRAS.481..307K}, not by the alert pipeline. The ZTF alert stream contains unreported detections of four of them, with two alerts during the rise of J1536+3151 in 2018 August, alerts from 2019 May onwards during the decline of J1401+1140, alerts from 2019 July for J0210+3159, and a single alert in 2019 June for J1039+7142.

For these 19 flares, the first visit flagged by the automated screening precedes the WISE onset in 17 cases, with a median delay of $\Delta t=t_\mathrm{Gaia}-t_\mathrm{IR}=-50$\,d and a full range of $-338$ to $+44$\,d (Table~\ref{tab:flares}). Pairing the same \gaia\ epochs with onsets drawn at random from the 87 covered objects yields a median $\Delta t$ of 550\,d, and none of 20\,000 permutations reaches the observed value of 50\,d ($p\approx5\times10^{-5}$). Since the WISE onsets are uncertain by up to about six months, the measured delays are consistent with infrared echoes of the optical flares but do not constrain the dust radius.

\begin{table*}
\caption{\gaia\ DR4 optical flares in infrared-, radio- and coronal-line-selected nuclear transients without a reported optical counterpart.}
\label{tab:flares}
\centering
\footnotesize
\setlength{\tabcolsep}{3.2pt}
\renewcommand{\arraystretch}{1.18}
\begin{tabular}{lcccrccccccc}
\hline\hline
Object & $z$ & $t_\mathrm{IR}$ & $\Delta t$ & $M_G$ & $\log\nu L_\nu$ & $t_{1/2,\mathrm{rise}}$ & $t_{1/2,\mathrm{decay}}$ & $(\gbp-\grp)_\mathrm{fl}$ & $T_\mathrm{phot}$ & $T_\mathrm{XP}$ & Offset \\
 & & (MJD) & (d) & (mag) & (erg\,s$^{-1}$) & (d) & (d) & (mag) & (kK) & (kK) & (pc) \\
\hline
J0758+0755$^{\rm c}$ & $0.059$$^{\rm p}$ & $57\,685$ & $-31$ & $-19.5$ & $43.10$ & $<68$ & $72^{+4}_{-4}$ & $0.14\pm0.11$ & $>6.1$ & $>6.6$ & $6.1\pm3.7$ \\
VT J0640+2803$^{\rm e}$ & $0.016$ & \ldots & \ldots & $-17.9$ & $42.43$ & $76^{+9}_{-6}$ & $70^{+6}_{-8}$ & $1.27\pm0.03$ & $>5.0$ & $>5.3$ & $2.8\pm0.5$$^{\dagger}$ \\
J1401+1140 & $0.093$$^{\rm p}$ & $58\,134$ & $-45$ & $-20.1$ & $43.35$ & $39^{+2}_{-3}$ & $123^{+10}_{-6}$ & $0.46\pm0.16$ & $>7.2$ & $>7.1$ & $23\pm5$$^{\dagger}$ \\
Pidgeot$^{\rm h}$ & $0.193$ & \ldots & \ldots & $-21.3$ & $43.87$ & \ldots & $199^{+17}_{-15}$ & $0.54\pm0.13$ & $>7.4$ & $>10$ & $11\pm3$ \\
J0743$-$2450$^{\rm g}$ & $0.032$ & $57\,488$ & $-40$ & $-19.6$ & $43.14$ & $27^{+3}_{-4}$ & $74^{+6}_{-6}$ & $1.52\pm0.10$ & $>5.0$ & $>6.2$ & $0.6\pm0.3$ \\
J0341$-$5342$^{\rm f}$ & $0.067$ & $57\,749$ & $-338$ & $-19.2$ & $42.97$ & $<33$ & $78^{+4}_{-6}$ & \ldots & \ldots & \ldots & $19\pm2$$^{\dagger}$ \\
J1022$-$1646 & $0.094$$^{\rm p}$ & $58\,824$ & $-47$ & $-19.0$ & $42.92$ & $<52$ & $26^{+1}_{-1}$ & $2.17\pm1.10$ & \ldots & $>10$ & $37\pm4$$^{\dagger}$ \\
J2159+1143 & $0.121$ & $57\,707$ & $+5$ & $-19.7$ & $43.20$ & $122^{+20}_{-17}$ & $54^{+5}_{-4}$ & $1.01\pm0.34$ & $>4.7$ & $>8.3$ & $41\pm4$$^{\dagger}$ \\
J0210+3159 & $0.050$ & $58\,334$ & $-50$ & $-17.4$ & $42.28$ & $40^{+8}_{-15}$ & $164^{+14}_{-8}$ & $0.67\pm0.25$ & $>5.0$ & $>7.9$ & $2.0\pm3.5$ \\
J1402+3922 & $0.064$ & $57\,387$ & $-40$ & $-18.0$ & $42.51$ & $34^{+4}_{-4}$ & $197^{+10}_{-10}$ & $1.30\pm0.19$ & $>4.2$ & $>3.8$ & $22\pm2$$^{\dagger}$ \\
J1115+0544$^{\rm a}$ & $0.090$ & $57\,174$ & $-28$ & $-19.3$ & $43.04$ & $<52$ & $164^{+8}_{-13}$ & $0.58\pm0.22$ & $>6.5$ & $>8.5$ & $3.1\pm2.3$ \\
J1536+3151 & $0.100$$^{\rm p}$ & $58\,515$ & $-171$ & $-18.0$ & $42.53$ & $<48$ & $113^{+15}_{-13}$ & $1.49\pm0.70$ & \ldots & $>4.3$ & $17\pm8$ \\
J1237+6327 & $0.097$$^{\rm p}$ & $57\,345$ & $-135$ & $-18.8$ & $42.83$ & $21^{+11}_{-17}$ & $22^{+1}_{-1}$ & $-0.22\pm0.58$ & $>12$ & $>20$ & $11\pm13$ \\
J1332+4423 & $0.067$ & $57\,015$ & $-140$ & $-17.7$ & $42.40$ & \ldots & $44^{+4}_{-3}$ & $1.82\pm0.79$ & $>3.7$ & $>7.7$ & $6.2\pm3.0$ \\
J1549+3327 & $0.086$ & $57\,233$ & $-133$ & $-18.0$ & $42.52$ & $<24$ & $110^{+6}_{-6}$ & $0.43\pm0.35$ & $>4.8$ & $>7.6$ & $4.1\pm5.9$ \\
J1315+0727 & $0.092$ & $57\,758$ & $-177$ & $-18.8$ & $42.85$ & $<42$ & $19^{+13}_{-9}$ & $1.31\pm0.26$ & $>3.8$ & $>3.3$ & $41\pm13$$^{\dagger}$ \\
WTP 17aamzew$^{\rm d}$ & $0.035$ & $57\,944$ & $-50$ & $-16.5$ & $41.89$ & $29^{+7}_{-7}$ & $98^{+27}_{-21}$ & $0.72\pm0.53$ & $>4.1$ & $>5.7$ & $5.2\pm4.1$ \\
J1647+3843$^{\rm b}$ & $0.086$ & $57\,971$ & $-57$ & $-18.1$ & $42.55$ & $<24$ & $110^{+9}_{-13}$ & $1.44\pm0.85$ & \ldots & $>5.4$ & $98\pm7$$^{\dagger}$ \\
J1039+7142 & $0.071$$^{\rm p}$ & $58\,783$ & $-154$ & $-18.0$ & $42.50$ & $53^{+11}_{-8}$ & $91^{+12}_{-14}$ & $-0.17\pm0.59$ & $>8.1$ & $>13$ & $8.4\pm3.9$ \\
J0622+3258 & $0.073$ & $57\,823$ & $+44$ & $-17.7$ & $42.39$ & $91^{+28}_{-33}$ & $36^{+22}_{-10}$ & \ldots & \ldots & \ldots & $30\pm7$$^{\dagger}$ \\
J0724+2753 & $0.086$$^{\rm p}$ & $57\,114$ & $-30$ & $-17.5$ & $42.33$ & $126^{+27}_{-22}$ & $165^{+21}_{-13}$ & $-0.69\pm2.03$ & $>5.4$ & $>7.6$ & $8.7\pm4.3$ \\
\hline
\end{tabular}
\tablefoot{$t_\mathrm{IR}$ is the WISE onset of \citet{2025A&A...695A.228N} or the disruption epoch of \citet{2024ApJ...961..211M}, and $\Delta t$ is the epoch of the first visit flagged by the automated screening minus $t_\mathrm{IR}$. $M_G$ is the peak absolute magnitude of the flare excess corrected for Galactic extinction, without K-correction, and $\nu L_\nu$ the corresponding peak luminosity at the pivot frequency of the $G$ band (Sect.~\ref{sec:data}). Rise and decay times are rest-frame half-light times from the Gaussian-rise and exponential-decay model. Colours are of the excess flux near peak and are not corrected for reddening. Temperatures are 90\% lower limits on the rest-frame blackbody colour temperature from epoch photometry ($T_\mathrm{phot}$) and from the flare component of the forward model of the epoch BP/RP spectra with the H$\alpha$ region excluded ($T_\mathrm{XP}$, Sect.~\ref{sec:colmeth}), without correction for host extinction. In the $t_\mathrm{IR}$ and $\Delta t$ columns \ldots\ marks objects without a WISE onset epoch, in the rise column a rise that is not constrained, in the colour column a flare colour that could not be measured, and in the temperature columns limits at the 3000\,K edge of the fitting grid. For J0341$-$5342 the colour and both temperatures are omitted because of contamination. Offsets are projected distances of the flaring source from the quiescent photocentre, and $^{\dagger}$ marks offsets that differ from zero at more than $3\sigma$ ($\chi^2$ for two degrees of freedom, Sect.~\ref{sec:methods}). Redshifts marked p are photometric. \tablefoottext{a}{Turn-on of a changing-look AGN reported by \citet{2019ApJ...874...44Y}.} \tablefoottext{b}{\gaia\ nuclear transient of 2017 \citep{2018MNRAS.481..307K}.} \tablefoottext{c}{1eRASS\,J075803.3+075526 \citep{2025MNRAS.542.1654E}, $z=0.0955$ in that work. The decay model does not fit the long tail.} \tablefoottext{d}{No optical counterpart in \citet{2024ApJ...961..211M}.} \tablefoottext{e}{Radio-selected (064001+28 in \citealt{2025A&A...704A...3K}), no WISE onset epoch available.} \tablefoottext{f}{Colours unreliable because of contamination in the BP/RP windows in a cluster field.} \tablefoottext{g}{Galactic latitude $-0.5\degr$ with $E(B-V)=0.60$ from \citet{2011ApJ...737..103S}, which is uncertain at this latitude.} \tablefoottext{h}{Variable ECLE \citep{2026MNRAS.549ag887C}, with a WISE onset between MJD 57042 and 57215 according to that work. \gaia\ observed the nucleus already brightening before this window, on MJD 56966. The rise is not constrained because the flare began before the first \gaia\ visit, and the decay model does not reproduce its plateau.}}
\end{table*}

One of the five WTP TDEs with \gaia\ coverage shows a counterpart. WTP\,17aamzew in NGC\,2981 brightened by 1.1\,mag in $G$ about 50\,d before its WISE-estimated disruption date, whereas \citet{2024ApJ...961..211M} found no optical counterpart in ASAS-SN and ATLAS data. J0758+0755 corresponds to the eROSITA TDE candidate 1eRASS\,J075803.3+075526, for which \citet{2025MNRAS.542.1654E,2026MNRAS.550g1150E} found no optical counterpart and inferred a peak at MJD $57530\pm40$ from a dust-ring model of the infrared light curve. \gaia\ observed the nucleus at its quiescent level on MJD 57478 and 3.7\,mag brighter on MJD 57654, after which it faded over more than three years. None of the 35 MIRONG hosts with at least five visits was flagged, although their onset epochs are not known and many precede the DR4 time span.

\begin{figure}
\centering
\includegraphics[width=\hsize]{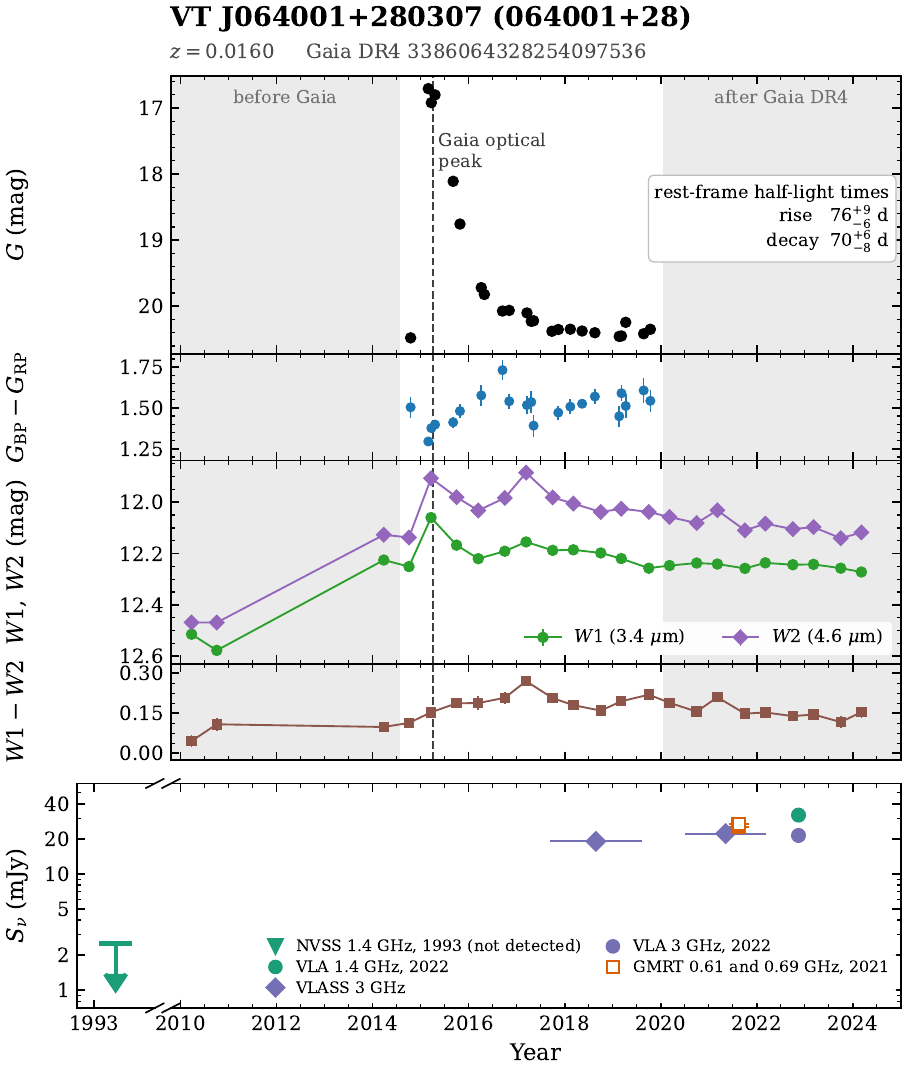}
\caption{Multiwavelength light curve of the radio-selected flare VT\,J0640+2803. From top to bottom, the panels show the \gaia\ DR4 $G$-band magnitude of the nuclear source, its observed $\gbp-\grp$ colour, the AllWISE and NEOWISE-R $W1$ and $W2$ light curves, the $W1-W2$ colour, and the radio flux densities from NVSS, VLASS, GMRT and the VLA \citep{2025ApJS..277...50K}. The NVSS non-detection of 1993 is shown on a separate time segment. The dashed line marks the optical peak, and the shaded regions lie outside the DR4 time span.}
\label{fig:vt0640}
\end{figure}

Among the 57 radio transients without a reported optical flare and with at least five visits, only VT\,J0640+2803 \citep[064001+28 in][]{2025A&A...704A...3K} shows a flare. Its nucleus brightened from $G=20.3$ to 16.7 in early 2015 and returned to quiescence by 2017, whereas \citet{2025A&A...704A...3K} noted only a 0.4\,mag variation in ASAS-SN data. Figure~\ref{fig:vt0640} shows its optical, infrared and radio light curves, with the radio measurements compiled by \citet{2025ApJS..277...50K}. The $W1$ and $W2$ light curves peak ($W1=12.06$\,mag) in the 2015 March visit, coincident with the optical maximum and about 0.15\,mag above the subsequent visits, while the nucleus had already brightened by about 0.3\,mag in $W1$ between 2010 and 2014. The source was not detected in NVSS in 1993 ($<2.5$\,mJy at 1.4\,GHz), whereas VLASS measured $19.1\pm1.9$\,mJy at 3\,GHz in its first epoch (2017-2019) and $22.2\pm2.2$\,mJy in its second (2020-2022), that is, 2.4-6.9\,yr after the optical peak in 2015.3. The VLA spectrum obtained in late 2022 declines from 33.7\,mJy at 1.26\,GHz to 7.8\,mJy at 11.5\,GHz, with $S_\nu\propto\nu^{-0.74\pm0.07}$ above 3\,GHz. The Giant Metrewave Radio Telescope (GMRT) flux densities at 0.61 and 0.69\,GHz measured in 2021 lie below the 1.26\,GHz value, suggesting a spectral turnover near 1\,GHz, although the two data sets differ in epoch and angular resolution. The 3\,GHz luminosity in the second VLASS epoch is $\nu L_\nu\approx4\times10^{38}$\,erg\,s$^{-1}$. Given the 22\,yr gap between NVSS and VLASS, the onset of the radio emission cannot be dated relative to the optical flare, and the data establish only that a steep-spectrum radio source was present 2.4-6.9\,yr after it. 

\begin{figure}
\centering
\includegraphics[width=\hsize]{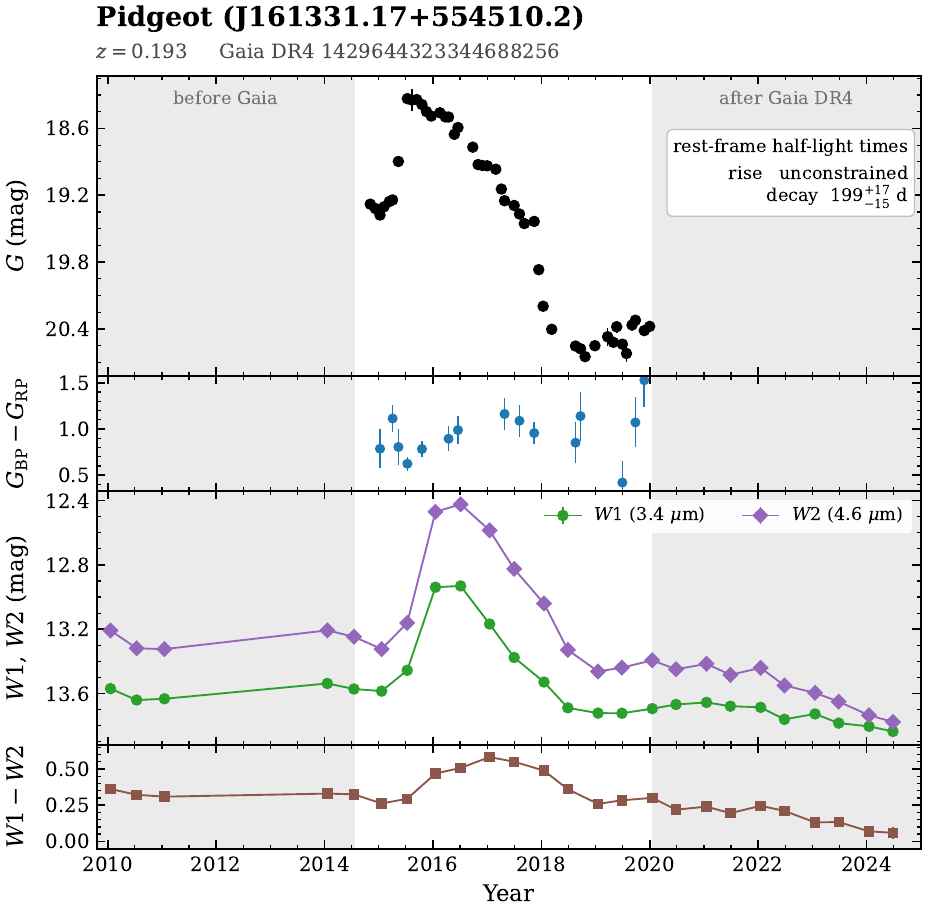}
\caption{Optical and mid-infrared light curves of the variable ECLE Pidgeot. From top to bottom, the panels show the \gaia\ DR4 $G$-band magnitude of the nuclear source, its observed $\gbp-\grp$ colour, the AllWISE and NEOWISE-R $W1$ and $W2$ light curves, and the $W1-W2$ colour. The shaded regions lie outside the DR4 time span.}
\label{fig:pidgeot}
\end{figure}

Among the ECLEs, the variable ECLE Pidgeot \citep{2026MNRAS.549ag887C} shows a nuclear flare in the \gaia\ data (Fig.~\ref{fig:pidgeot}), whereas \citet{2026MNRAS.549ag887C} found no optical counterpart to its mid-infrared outburst. The nucleus was already at $G\approx19.1$ at the first \gaia\ visit in 2014 November, brightened to $G=18.3$ in 2015, remained close to this level until mid-2016, and faded to its quiescent level of $G\approx20.4$ by 2018, an amplitude of about 2.2\,mag. A $G=15.9$ star lies 2.2\arcsec\ from the nucleus, but its own DR4 epoch photometry is constant to 0.003\,mag, and the brightening of the nucleus is present at all scan angles, so neither blending nor scan-angle effects can account for it. The WISE light curve starts to rise in 2015 July, after the onset of the optical flare, and peaks in 2016 at $W1=12.93$\,mag, about 0.65\,mag above quiescence. At $z=0.193$ the flare reached $M_G=-21.3$ and $\nu L_\nu=7.4\times10^{43}$\,erg\,s$^{-1}$, the highest values in our sample. Its excess colour of $\gbp-\grp=0.54\pm0.13$ gives $T>7400$\,K from the photometry and $T>10\,000$\,K from the spectra, its flare spectrum shows the strongest H$\alpha$ excess in the sample (Sect.~\ref{sec:colours}), and the flaring source lies $11\pm3$\,pc from the quiescent photocentre, an offset that is not significant at the $3\sigma$ level in the $\chi^2$ test ($p=0.003$). Because the flare began before the first \gaia\ visit, its rise time is not constrained, and its decay time of 199\,d is indicative, since the decay model does not reproduce the plateau. The second variable ECLE with a mid-infrared outburst within the DR4 time span, Raticate \citep{2026MNRAS.549ag887C}, began its second outburst around 2017 September, but its nucleus ($G\approx20.9$) shows no optical flare in the five \gaia\ visits obtained after that date, which constrains any optical flare to $M_G>-16.9$.

\subsection{Luminosities and limits}

The flares reached peak absolute magnitudes of $M_G=-16.5$ to $-21.3$ (median $-18.1$) at apparent magnitudes of $G=16.8$-20.7 (median 19.4), and 16 of the 21 flares in Table~\ref{tab:flares} peaked before 2018. The corresponding peak luminosities of the flare excess in the $G$ band are $\nu L_\nu=7.8\times10^{41}$-$7.4\times10^{43}$\,erg\,s$^{-1}$ (median $3.5\times10^{42}$\,erg\,s$^{-1}$), compared with $4.1\times10^{42}$-$2.4\times10^{43}$\,erg\,s$^{-1}$ for the optical TDEs in our control sample. For the 68 covered objects without a counterpart, the screening thresholds correspond to a median limit of $M_G>-17.3$ (16th-84th percentiles $-18.5$ to $-16.2$) on the peak of any optical flare. The median interval between \gaia\ visits is 39\,d, but 10\% of the intervals exceed 146\,d, so that short flares can fall between visits.

\subsection{Rise and decay times}

The rest-frame half-light decay times of the optically dark flares range from 19 to 199\,d with a median of 91\,d (Table~\ref{tab:flares} and Fig.~\ref{fig:example}), compared with 23-87\,d (median 45\,d) for the five optical TDEs analysed in the same way. The rise is resolved in 11 flares, with half-light rise times of 21-126\,d (median 40\,d), whereas for eight flares the \gaia\ sampling yields only upper limits between 24 and 68\,d. The model does not reproduce the slowly fading tail of J0758+0755, the broad maximum of VT\,J0640+2803 or the plateau of Pidgeot (reduced $\chi^2$ of 37, 69 and 46 before rescaling), so the timescales of these three flares should be regarded as indicative. Where WISE coverage is available, the infrared light curves rise after the optical peak and decline over several years (Figs.~\ref{fig:example}, \ref{fig:app_lc} and \ref{fig:app_lc2}).

\subsection{Colours and temperatures}
\label{sec:colours}

The excess colours of the flares span $\gbp-\grp=-0.7$ to 2.2, with uncertainties exceeding 0.5\,mag at both extremes (Table~\ref{tab:flares} and Fig.~\ref{fig:app_xp}). The 90\% lower limits on the temperature range from 3700 to 8100\,K from the photometry and from 3300 to 10\,000\,K from the spectra for all flares with a measured limit except J1237+6327 ($T_\mathrm{phot}>12$\,kK, $T_\mathrm{XP}>20$\,kK) and J1039+7142 ($T_\mathrm{XP}>13$\,kK). Among the control objects analysed in the same way, AT~2019azh \citep{2021MNRAS.500.1673H} and ASASSN-15oi \citep{2016MNRAS.463.3813H} yield $T>9200$\,K from the photometry for both and $T>12\,600$\,K and $T>11\,000$\,K from the spectra, whereas the dusty TDEs AT~2017gge \citep{2022MNRAS.517...76O} and AT~2018gn \citep{2024ApJ...966..136W} yield $T>5600$\,K and $T>5800$\,K from the photometry and $T>9000$\,K and $T>6800$\,K from the spectra. Only J1237+6327 ($T_\mathrm{XP}>20$\,kK) and J1039+7142 ($T_\mathrm{XP}>13$\,kK) have spectroscopic limits exceeding those of the unreddened TDEs. If the flares had the spectrum of a $2\times10^4$\,K blackbody, 14 of the 20 with measured colours would require host reddening of $E(B-V)>0.2$\,mag (median 0.6\,mag). None of the optically dark flares with at least three well-measured colours shows a significant colour evolution, with slopes of $0.10\pm0.12$\,mag per 100\,d for VT\,J0640+2803 over 241\,d and $-0.54\pm0.64$\,mag per 100\,d for J0743$-$2450 over 136\,d, whereas AT~2018gn reddened at $0.28\pm0.09$\,mag per 100\,d. After the renormalisation of the $\gbp$ and $\grp$ uncertainties, J1401+1140 no longer has three well-measured colours. The flare spectra show an H$\alpha$ excess above the fitted blackbody in six flares, Pidgeot ($S/N=13.6$), J1401+1140 (5.8), J0758+0755 (5.6), J0743$-$2450 (5.5), VT\,J0640+2803 (5.3) and J0724+2753 (5.0). In each of these spectra the excess exceeds the largest value measured in about 25 windows away from strong lines, where the excess has a median S/N close to zero and an rms of 0.4-1.8. Because the host is a separate component of the model, the excess traces line emission that varied with the flare. Among the control objects, the dusty TDEs AT~2017gge and AT~2018gn show H$\alpha$ excesses at S/N of 18.9 and 9.5. The resolution of the epoch spectra does not allow other lines to be separated from the continuum. In the mid-infrared, the $W1-W2$ colour of 19 of the 21 nuclei became redder during the infrared flare, by a median of 0.46\,mag, reaching $W1-W2=0.27$-1.17 (Figs.~\ref{fig:example}--\ref{fig:pidgeot}, \ref{fig:app_lc} and \ref{fig:app_lc2}), as expected for emission from warm dust heated by the flare. VT\,J0640+2803 and J0622+3258 show the smallest changes (0.17 and 0.19\,mag).

\begin{figure}
\centering
\includegraphics[width=\hsize]{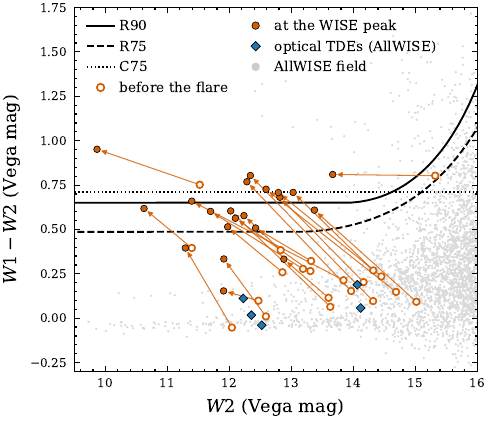}
\caption{WISE colour-magnitude diagram of the nuclei of the optically dark flares before the flare (open circles) and at the peak of the WISE light curve (filled circles), connected by arrows. Blue diamonds are the optical TDEs of the control sample at their AllWISE colours, and grey points are AllWISE sources in a 0.8\,deg$^2$ field in Bo\"otes. Solid, dashed and dotted lines mark the R90, R75 and C75 AGN selection criteria of \citet{2018ApJS..234...23A}.}
\label{fig:wisecolour}
\end{figure}

Figure~\ref{fig:wisecolour} places the nuclei in the WISE colour-magnitude diagram used to select AGN \citep{2018ApJS..234...23A}. Before the flares, only J0341$-$5342 satisfies the criterion of \citet{2018ApJS..234...23A} for 90\% reliability (R90), and two nuclei satisfy that for 75\% reliability (R75). At the WISE peak, the emission of the flare alone moves 9 of the 21 nuclei into the R90 region and 17 into the R75 region, so a single WISE epoch obtained during such a flare would classify about half of them as AGN. The pre-flare colours argue against luminous AGN in most hosts, but do not exclude low-luminosity AGN whose mid-infrared emission is dominated by the host galaxy. The changing-look AGN J1115+0544 \citep{2019ApJ...874...44Y}, for example, had $W1-W2=0.15$ before its flare.

\subsection{Astrometric offsets}
\label{sec:astrometry}

The epoch astrometry locates the flaring sources with a median uncertainty of 2.7\,mas, corresponding to 3.7\,pc at the redshifts of the sample, and reaches 0.5\,mas for the best-measured flares (Table~\ref{tab:flares} and Fig.~\ref{fig:app_astro}). For 12 of the 21 flares the offset from the quiescent photocentre is consistent with zero at the $3\sigma$ level. The remaining nine lie 8-23\,mas (2.8-41\,pc, projected) from it, except the previously known transient in J1647+3843 at $59\pm4$\,mas ($98\pm7$\,pc). The other eight are VT\,J0640+2803 ($8.2\pm1.4$\,mas, $2.8\pm0.5$\,pc), J1401+1140 ($13.0\pm2.7$\,mas, $23\pm5$\,pc), J0341$-$5342 ($14.2\pm1.4$\,mas, $19\pm2$\,pc), J1402+3922 ($17.0\pm1.5$\,mas, $22\pm2$\,pc), J2159+1143 ($18.4\pm1.6$\,mas, $41\pm4$\,pc), J1022$-$1646 ($20.3\pm2.1$\,mas, $37\pm4$\,pc), J0622+3258 ($20.6\pm4.8$\,mas, $30\pm7$\,pc) and J1315+0727 ($23.0\pm7.2$\,mas, $41\pm13$\,pc). At the peak of each flare, the photocentre of the nucleus moved by a median of 5\,mas (0.7-27\,mas), the product of the offset and the fraction of the flux contributed by the flare. Such shifts are far below the precision of ground-based positions and are measurable only because \gaia\ records the position of the source at every transit. Known nuclear transients analysed in the same way show offsets of the same size. Three of the five optical TDEs and three of the six infrared flares with a known optical transient have significant offsets, among them AT~2019qiz \citep{2020MNRAS.499..482N} and AT~2019dsg \citep{2021NatAs...5..510S}, and their offsets range from $0.1\pm0.4$\,mas ($0.0\pm0.2$\,pc) for AT~2019azh to $24.4\pm0.8$\,mas ($32\pm1$\,pc) for AT~2017gge. In angular units the offsets of the optically dark flares and of the known nuclear transients are indistinguishable (Kolmogorov-Smirnov $p=0.60$), and only J1647+3843 lies outside the range spanned by the known events. Offsets of up to about 25\,mas can therefore arise from host structure within the \gaia\ window, where the photocentre of the quiescent galaxy need not coincide with its nucleus. J0743$-$2450 lies at a Galactic latitude of $-0.5\degr$, where a foreground Galactic transient is a plausible alternative. Its flaring source coincides with the photocentre of the galaxy nucleus to within $1.0\pm0.5$\,mas ($0.6\pm0.3$\,pc), and the parallax and proper motion of the quiescent \gaia\ source are consistent with zero, which favours a nuclear origin but does not exclude a chance alignment.

\section{Discussion and conclusions}
\label{sec:discussion}

About one fifth of the infrared nuclear transients without a reported optical counterpart were accompanied by an optical flare in the \gaia\ data, which rose a median of 50\,d before the infrared onset. None of these flares was announced by the \gaia\ Science Alerts, which monitored the same photometry in real time. Because flares below the screening thresholds or within sampling gaps are missed, this fraction is a lower limit. Three quarters of the detected flares peaked fainter than $G=18.5$, well below the ASAS-SN limit, and a similar fraction peaked before 2018, when no deep optical survey monitored the whole sky. In addition, the Flaires and WTP selections relied on TNS cross-matches, which are incomplete for faint nuclear transients in those years. For a substantial part of these samples, the label optically dark therefore reflects survey coverage and reporting rather than an intrinsic absence of optical emission.

The detected flares have peak luminosities comparable to those of optical TDEs and other nuclear transients ($M_G\approx-17$ to $-21$) and decay on timescales of three weeks to six months, similar to or longer than those of the optical TDEs in our control sample, but their colours are redder than those of unreddened TDEs. Moderate host extinction of $E(B-V)\approx0.3$-0.9\,mag provides one explanation and would also be consistent with the strong dust echoes of these events. An intrinsically cooler population, such as flares in active nuclei, provides another, and several hosts are known to be active, including the changing-look AGN SDSS\,J1115+0544 \citep{2019ApJ...874...44Y}. Before the flares, however, the WISE colours of 20 of the 21 hosts show no sign of a luminous AGN (Sect.~\ref{sec:colours}). \gaia\ photometry, low-resolution spectra and astrometry alone cannot classify the individual events. The H$\alpha$ excess in six of the flare spectra shows that these flares were accompanied by variable line emission from gas in the nucleus, as observed in both TDEs and AGN flares, but the resolution of the epoch spectra does not allow the widths of the lines to be measured. The flare spectrum of J0758+0755 shows an H$\alpha$ excess that varied with the flare (Sect.~\ref{sec:colours}), and the same nucleus was detected as a supersoft X-ray source by eROSITA in 2020 \citep{2025MNRAS.542.1654E}, making it the strongest TDE candidate in the sample. Its redshift is photometric in Flaires ($z=0.059$), whereas \citet{2025MNRAS.542.1654E} list $z=0.0955$, which would make its peak 1.1\,mag brighter.

The DR4 epoch astrometry places 20 of the 21 flares within 25\,mas of the quiescent photocentres, the range spanned by known nuclear TDEs analysed in the same way, and 12 of them are consistent with no offset. For the best-measured events, J0743$-$2450 ($0.6\pm0.3$\,pc) and VT\,J0640+2803 ($2.8\pm0.5$\,pc), the flaring source lies within a region comparable to the typical effective radius of a nuclear star cluster, a few parsecs \citep{2020A&ARv..28....4N}. Such a positional test is not possible with ground-based imaging and makes the DR4 epoch astrometry a direct probe of the nuclear origin of transients in the 2014-2020 window. The astrometry supports a nuclear origin for the optically dark flares, but it cannot exclude supernovae within the central few tens of parsecs, and offsets of tens of parsecs are more likely to reflect the structure of the host than a true displacement. The previously reported \gaia\ transient in J1647+3843 lies outside the range of the known nuclear events, so an off-nuclear origin cannot be excluded for it. The radio-selected VT\,J0640+2803 combines a nuclear position (within 3\,pc) with a red ($\gbp-\grp=1.27\pm0.03$ in the excess flux, $T>5000$\,K) and moderately luminous ($M_G=-17.9$) flare whose colour remained constant over 240\,d, and its flare spectrum shows an H$\alpha$ excess. Spectroscopy of its host and further radio monitoring are required to establish its nature. The flare in the ECLE Pidgeot shows that even a luminous optical flare ($M_G=-21.3$) that precedes a coronal-line and infrared outburst can remain unreported when it occurs before 2018 and peaks at $G\approx18.3$ in total light.

For the remaining 68 covered objects, \gaia\ constrains any optical flare near the infrared onset to be fainter than $M_G\approx-17.3$ or to have occurred within a sampling gap. These limits approach the faint end of the optical TDE luminosity function, so a population of heavily reddened or intrinsically faint events remains possible. The same approach can be applied to the full Flaires catalogue and to future infrared and radio samples, and the DR4 epoch astrometry provides a positional test for any nuclear transient within the 2014-2020 window. Seven of the redshifts in Table~\ref{tab:flares} are photometric, and the corresponding luminosities should be treated with caution.

\begin{acknowledgements}

{\L}.W. acknowledges support from the Polish National Science Centre DAINA grant No 2024/52/L/ST9/00210.
{\L}.W. acknowledges support from the EU's Horizon Europe Research and Innovation programme ACME No 101131928 and MNiSW grant DIR/WK/2018/12.

BHTOM is based on the open-source TOM Toolkit by Las Cumbres Observatory and has been developed with funding from the OPTICON-RadioNet Pilot (ORP) of the European Union's Horizon 2020 research and innovation programme under grant agreement No 101004719 (2021-2025). This project has received funding from the European Union's Horizon Europe Research and Innovation programme ACME under grant agreement No 101131928 (2024-2028).

This publication makes use of data products from the Wide-field Infrared Survey Explorer, which is a joint project of the University of California, Los Angeles, and the Jet Propulsion Laboratory/California Institute of Technology, funded by the National Aeronautics and Space Administration.
This publication also makes use of data products from NEOWISE, which is a project of the Jet Propulsion Laboratory/California Institute of Technology, funded by the Planetary Science Division of the National Aeronautics and Space Administration.

This work presents results from the European Space Agency (ESA) space mission \gaia. \gaia\ data are being processed by the \gaia\ Data Processing and Analysis Consortium (DPAC). Funding for the DPAC is provided by national institutions, in particular the institutions participating in the \gaia\ MultiLateral Agreement (MLA). The \gaia\ mission website is \url{https://www.cosmos.esa.int/gaia}. The \gaia\ archive website is \url{https://archives.esac.esa.int/gaia}.

This work made use of the following software packages \texttt{Astropy} \citep{2013A&A...558A..33A}, \texttt{GaiaXPy} \citep{2026zndo..24749625R}, \texttt{dust\_extinction} \citep{2024JOSS....9.7023G}, \texttt{matplotlib} \citep{2007CSE.....9...90H} and \texttt{numpy} \citep{2020Natur.585..357H}.

\end{acknowledgements}

\bibliographystyle{aa}
\bibliography{ref}

@ARTICLE{2021ARA&A..59...21G,
       author = {{Gezari}, Suvi},
        title = "{Tidal Disruption Events}",
      journal = {\araa},
         year = 2021,
        month = sep,
       volume = {59},
        pages = {21-58},
          doi = {10.1146/annurev-astro-111720-030029},
archivePrefix = {arXiv},
       eprint = {2104.14580},
 primaryClass = {astro-ph.HE},
       adsurl = {https://ui.adsabs.harvard.edu/abs/2021ARA&A..59...21G}
}

@ARTICLE{2021ApJ...908....4V,
       author = {{van Velzen}, Sjoert and {Gezari}, Suvi and {Hammerstein}, Erica and {Roth}, Nathaniel and {Frederick}, Sara and {Ward}, Charlotte and {Hung}, Tiara and {Cenko}, S. Bradley and {Stein}, Robert and {Perley}, Daniel A. and {Taggart}, Kirsty and {Foley}, Ryan J. and {Sollerman}, Jesper and {Blagorodnova}, Nadejda and {Andreoni}, Igor and {Bellm}, Eric C. and {Brinnel}, Valery and {De}, Kishalay and {Dekany}, Richard and {Feeney}, Michael and {Fremling}, Christoffer and {Giomi}, Matteo and {Golkhou}, V. Zach and {Graham}, Matthew J. and {Ho}, Anna. Y.~Q. and {Kasliwal}, Mansi M. and {Kilpatrick}, Charles D. and {Kulkarni}, Shrinivas R. and {Kupfer}, Thomas and {Laher}, Russ R. and {Mahabal}, Ashish and {Masci}, Frank J. and {Miller}, Adam A. and {Nordin}, Jakob and {Riddle}, Reed and {Rusholme}, Ben and {van Santen}, Jakob and {Sharma}, Yashvi and {Shupe}, David L. and {Soumagnac}, Maayane T.},
        title = "{Seventeen Tidal Disruption Events from the First Half of ZTF Survey Observations: Entering a New Era of Population Studies}",
      journal = {\apj},
         year = 2021,
        month = feb,
       volume = {908},
       number = {1},
          eid = {4},
        pages = {4},
          doi = {10.3847/1538-4357/abc258},
archivePrefix = {arXiv},
       eprint = {2001.01409},
 primaryClass = {astro-ph.HE},
       adsurl = {https://ui.adsabs.harvard.edu/abs/2021ApJ...908....4V}
}

@ARTICLE{2023ApJ...955L...6Y,
       author = {{Yao}, Yuhan and {Ravi}, Vikram and {Gezari}, Suvi and {van Velzen}, Sjoert and {Lu}, Wenbin and {Schulze}, Steve and {Somalwar}, Jean J. and {Kulkarni}, S.~R. and {Hammerstein}, Erica and {Nicholl}, Matt and {Graham}, Matthew J. and {Perley}, Daniel A. and {Cenko}, S. Bradley and {Stein}, Robert and {Ricarte}, Angelo and {Chadayammuri}, Urmila and {Quataert}, Eliot and {Bellm}, Eric C. and {Bloom}, Joshua S. and {Dekany}, Richard and {Drake}, Andrew J. and {Groom}, Steven L. and {Mahabal}, Ashish A. and {Prince}, Thomas A. and {Riddle}, Reed and {Rusholme}, Ben and {Sharma}, Yashvi and {Sollerman}, Jesper and {Yan}, Lin},
        title = "{Tidal Disruption Event Demographics with the Zwicky Transient Facility: Volumetric Rates, Luminosity Function, and Implications for the Local Black Hole Mass Function}",
      journal = {\apjl},
         year = 2023,
        month = sep,
       volume = {955},
       number = {1},
          eid = {L6},
        pages = {L6},
          doi = {10.3847/2041-8213/acf216},
archivePrefix = {arXiv},
       eprint = {2303.06523},
 primaryClass = {astro-ph.HE},
       adsurl = {https://ui.adsabs.harvard.edu/abs/2023ApJ...955L...6Y}
}

@ARTICLE{2023ApJ...942....9H,
       author = {{Hammerstein}, Erica and {van Velzen}, Sjoert and {Gezari}, Suvi and {Cenko}, S. Bradley and {Yao}, Yuhan and {Ward}, Charlotte and {Frederick}, Sara and {Villanueva}, Natalia and {Somalwar}, Jean J. and {Graham}, Matthew J. and {Kulkarni}, Shrinivas R. and {Stern}, Daniel and {Andreoni}, Igor and {Bellm}, Eric C. and {Dekany}, Richard and {Dhawan}, Suhail and {Drake}, Andrew J. and {Fremling}, Christoffer and {Gatkine}, Pradip and {Groom}, Steven L. and {Ho}, Anna Y.~Q. and {Kasliwal}, Mansi M. and {Karambelkar}, Viraj and {Kool}, Erik C. and {Masci}, Frank J. and {Medford}, Michael S. and {Perley}, Daniel A. and {Purdum}, Josiah and {van Roestel}, Jan and {Sharma}, Yashvi and {Sollerman}, Jesper and {Taggart}, Kirsty and {Yan}, Lin},
        title = "{The Final Season Reimagined: 30 Tidal Disruption Events from the ZTF-I Survey}",
      journal = {\apj},
         year = 2023,
        month = jan,
       volume = {942},
       number = {1},
          eid = {9},
        pages = {9},
          doi = {10.3847/1538-4357/aca283},
archivePrefix = {arXiv},
       eprint = {2203.01461},
 primaryClass = {astro-ph.HE},
       adsurl = {https://ui.adsabs.harvard.edu/abs/2023ApJ...942....9H}
}

@ARTICLE{2016MNRAS.458..575L,
       author = {{Lu}, Wenbin and {Kumar}, Pawan and {Evans}, Neal J.},
        title = "{Infrared emission from tidal disruption events - probing the pc-scale dust content around galactic nuclei}",
      journal = {\mnras},
         year = 2016,
        month = may,
       volume = {458},
       number = {1},
        pages = {575-581},
          doi = {10.1093/mnras/stw307},
archivePrefix = {arXiv},
       eprint = {1512.00020},
 primaryClass = {astro-ph.HE},
       adsurl = {https://ui.adsabs.harvard.edu/abs/2016MNRAS.458..575L}
}

@ARTICLE{2016ApJ...829...19V,
       author = {{van Velzen}, S. and {Mendez}, A.~J. and {Krolik}, J.~H. and {Gorjian}, V.},
        title = "{Discovery of Transient Infrared Emission from Dust Heated by Stellar Tidal Disruption Flares}",
      journal = {\apj},
         year = 2016,
        month = sep,
       volume = {829},
       number = {1},
          eid = {19},
        pages = {19},
          doi = {10.3847/0004-637X/829/1/19},
archivePrefix = {arXiv},
       eprint = {1605.04304},
 primaryClass = {astro-ph.HE},
       adsurl = {https://ui.adsabs.harvard.edu/abs/2016ApJ...829...19V}
}

@ARTICLE{2016ApJ...828L..14J,
       author = {{Jiang}, Ning and {Dou}, Liming and {Wang}, Tinggui and {Yang}, Chenwei and {Lyu}, Jianwei and {Zhou}, Hongyan},
        title = "{The WISE Detection of an Infrared Echo in Tidal Disruption Event ASASSN-14li}",
      journal = {\apjl},
         year = 2016,
        month = sep,
       volume = {828},
       number = {1},
          eid = {L14},
        pages = {L14},
          doi = {10.3847/2041-8205/828/1/L14},
archivePrefix = {arXiv},
       eprint = {1605.04640},
 primaryClass = {astro-ph.HE},
       adsurl = {https://ui.adsabs.harvard.edu/abs/2016ApJ...828L..14J}
}

@ARTICLE{2024ApJ...961..211M,
       author = {{Masterson}, Megan and {De}, Kishalay and {Panagiotou}, Christos and {Kara}, Erin and {Arcavi}, Iair and {Eilers}, Anna-Christina and {Frostig}, Danielle and {Gezari}, Suvi and {Grotova}, Iuliia and {Liu}, Zhu and {Malyali}, Adam and {Meisner}, Aaron M. and {Merloni}, Andrea and {Newsome}, Megan and {Rau}, Arne and {Simcoe}, Robert A. and {van Velzen}, Sjoert},
        title = "{A New Population of Mid-infrared-selected Tidal Disruption Events: Implications for Tidal Disruption Event Rates and Host Galaxy Properties}",
      journal = {\apj},
         year = 2024,
        month = feb,
       volume = {961},
       number = {2},
          eid = {211},
        pages = {211},
          doi = {10.3847/1538-4357/ad18bb},
archivePrefix = {arXiv},
       eprint = {2401.01403},
 primaryClass = {astro-ph.HE},
       adsurl = {https://ui.adsabs.harvard.edu/abs/2024ApJ...961..211M}
}

@ARTICLE{2021ApJS..252...32J,
       author = {{Jiang}, Ning and {Wang}, Tinggui and {Dou}, Liming and {Shu}, Xinwen and {Hu}, Xueyang and {Liu}, Hui and {Wang}, Yibo and {Yan}, Lin and {Sheng}, Zhenfeng and {Yang}, Chenwei and {Sun}, Luming and {Zhou}, Hongyan},
        title = "{Mid-infrared Outbursts in Nearby Galaxies (MIRONG). I. Sample Selection and Characterization}",
      journal = {\apjs},
         year = 2021,
        month = feb,
       volume = {252},
       number = {2},
          eid = {32},
        pages = {32},
          doi = {10.3847/1538-4365/abd1dc},
archivePrefix = {arXiv},
       eprint = {2012.06806},
 primaryClass = {astro-ph.GA},
       adsurl = {https://ui.adsabs.harvard.edu/abs/2021ApJS..252...32J}
}

@ARTICLE{2025A&A...695A.228N,
       author = {{Necker}, J. and {Graikou}, E. and {Kowalski}, M. and {Franckowiak}, A. and {Nordin}, J. and {Pernice}, T. and {van Velzen}, S. and {Veres}, P.~M.},
        title = "{Flaires: A comprehensive catalog of dust echo-like infrared flares}",
      journal = {\aap},
         year = 2025,
        month = mar,
       volume = {695},
          eid = {A228},
        pages = {A228},
          doi = {10.1051/0004-6361/202451340},
archivePrefix = {arXiv},
       eprint = {2407.01039},
 primaryClass = {astro-ph.HE},
       adsurl = {https://ui.adsabs.harvard.edu/abs/2025A&A...695A.228N}
}

@ARTICLE{2018Sci...361..482M,
       author = {{Mattila}, S. and {P{\'e}rez-Torres}, M. and {Efstathiou}, A. and {Mimica}, P. and {Fraser}, M. and {Kankare}, E. and {Alberdi}, A. and {Aloy}, M. {\'A}. and {Heikkil{\"a}}, T. and {Jonker}, P.~G. and {Lundqvist}, P. and {Mart{\'\i}-Vidal}, I. and {Meikle}, W.~P.~S. and {Romero-Ca{\~n}izales}, C. and {Smartt}, S.~J. and {Tsygankov}, S. and {Varenius}, E. and {Alonso-Herrero}, A. and {Bondi}, M. and {Fransson}, C. and {Herrero-Illana}, R. and {Kangas}, T. and {Kotak}, R. and {Ram{\'\i}rez-Olivencia}, N. and {V{\"a}is{\"a}nen}, P. and {Beswick}, R.~J. and {Clements}, D.~L. and {Greimel}, R. and {Harmanen}, J. and {Kotilainen}, J. and {Nandra}, K. and {Reynolds}, T. and {Ryder}, S. and {Walton}, N.~A. and {Wiik}, K. and {{\"O}stlin}, G.},
        title = "{A dust-enshrouded tidal disruption event with a resolved radio jet in a galaxy merger}",
      journal = {Science},
         year = 2018,
        month = aug,
       volume = {361},
       number = {6401},
        pages = {482-485},
          doi = {10.1126/science.aao4669},
archivePrefix = {arXiv},
       eprint = {1806.05717},
 primaryClass = {astro-ph.GA},
       adsurl = {https://ui.adsabs.harvard.edu/abs/2018Sci...361..482M}
}

@ARTICLE{2023ApJ...959L..19D,
       author = {{Dodd}, Sierra A. and {Nukala}, Arya and {Connor}, Isabelle and {Auchettl}, Katie and {French}, K.~D. and {Law-Smith}, Jamie A.~P. and {Hammerstein}, Erica and {Ramirez-Ruiz}, Enrico},
        title = "{Mid-infrared Outbursts in Nearby Galaxies: Nuclear Obscuration and Connections to Hidden Tidal Disruption Events and Changing-look Active Galactic Nuclei}",
      journal = {\apjl},
         year = 2023,
        month = dec,
       volume = {959},
       number = {2},
          eid = {L19},
        pages = {L19},
          doi = {10.3847/2041-8213/ad1112},
archivePrefix = {arXiv},
       eprint = {2307.05670},
 primaryClass = {astro-ph.GA},
       adsurl = {https://ui.adsabs.harvard.edu/abs/2023ApJ...959L..19D}
}

@ARTICLE{2020PASP..132c5001L,
       author = {{Lacy}, M. and {Baum}, S.~A. and {Chandler}, C.~J. and {Chatterjee}, S. and {Clarke}, T.~E. and {Deustua}, S. and {English}, J. and {Farnes}, J. and {Gaensler}, B.~M. and {Gugliucci}, N. and {Hallinan}, G. and {Kent}, B.~R. and {Kimball}, A. and {Law}, C.~J. and {Lazio}, T.~J.~W. and {Marvil}, J. and {Mao}, S.~A. and {Medlin}, D. and {Mooley}, K. and {Murphy}, E.~J. and {Myers}, S. and {Osten}, R. and {Richards}, G.~T. and {Rosolowsky}, E. and {Rudnick}, L. and {Schinzel}, F. and {Sivakoff}, G.~R. and {Sjouwerman}, L.~O. and {Taylor}, R. and {White}, R.~L. and {Wrobel}, J. and {Andernach}, H. and {Beasley}, A.~J. and {Berger}, E. and {Bhatnager}, S. and {Birkinshaw}, M. and {Bower}, G.~C. and {Brandt}, W.~N. and {Brown}, S. and {Burke-Spolaor}, S. and {Butler}, B.~J. and {Comerford}, J. and {Demorest}, P.~B. and {Fu}, H. and {Giacintucci}, S. and {Golap}, K. and {G{\"u}th}, T. and {Hales}, C.~A. and {Hiriart}, R. and {Hodge}, J. and {Horesh}, A. and {Ivezi{\'c}}, {\v{Z}}. and {Jarvis}, M.~J. and {Kamble}, A. and {Kassim}, N. and {Liu}, X. and {Loinard}, L. and {Lyons}, D.~K. and {Masters}, J. and {Mezcua}, M. and {Moellenbrock}, G.~A. and {Mroczkowski}, T. and {Nyland}, K. and {O'Dea}, C.~P. and {O'Sullivan}, S.~P. and {Peters}, W.~M. and {Radford}, K. and {Rao}, U. and {Robnett}, J. and {Salcido}, J. and {Shen}, Y. and {Sobotka}, A. and {Witz}, S. and {Vaccari}, M. and {van Weeren}, R.~J. and {Vargas}, A. and {Williams}, P.~K.~G. and {Yoon}, I.},
        title = "{The Karl G. Jansky Very Large Array Sky Survey (VLASS). Science Case and Survey Design}",
      journal = {\pasp},
         year = 2020,
        month = mar,
       volume = {132},
       number = {1009},
          eid = {035001},
        pages = {035001},
          doi = {10.1088/1538-3873/ab63eb},
archivePrefix = {arXiv},
       eprint = {1907.01981},
 primaryClass = {astro-ph.IM},
       adsurl = {https://ui.adsabs.harvard.edu/abs/2020PASP..132c5001L}
}

@ARTICLE{2022ApJ...938...43Z,
       author = {{Zhang}, Fabao and {Shu}, Xinwen and {Sun}, Luming and {Yang}, Lei and {Jiang}, Ning and {Dou}, Liming and {Wang}, Jianguo and {Wang}, Tinggui},
        title = "{Transient Radio Emission from Low-redshift Galaxies at z < 0.3 Revealed by the VLASS and FIRST Surveys}",
      journal = {\apj},
         year = 2022,
        month = oct,
       volume = {938},
       number = {1},
          eid = {43},
        pages = {43},
          doi = {10.3847/1538-4357/ac8a9a},
archivePrefix = {arXiv},
       eprint = {2208.08308},
 primaryClass = {astro-ph.GA},
       adsurl = {https://ui.adsabs.harvard.edu/abs/2022ApJ...938...43Z}
}

@ARTICLE{2025ApJ...982..163S,
       author = {{Somalwar}, Jean J. and {Ravi}, Vikram and {Dong}, Dillon Z. and {Hammerstein}, Erica and {Hallinan}, Gregg and {Law}, Casey and {Miller}, Jessie and {Myers}, Steven T. and {Yao}, Yuhan and {Dekany}, Richard and {Graham}, Matthew and {Groom}, Steven L. and {Purdum}, Josiah and {Wold}, Avery},
        title = "{VLASS Tidal Disruption Events with Optical Flares. I. The Sample and a Comparison to Optically Selected TDEs}",
      journal = {\apj},
         year = 2025,
        month = apr,
       volume = {982},
       number = {2},
          eid = {163},
        pages = {163},
          doi = {10.3847/1538-4357/adba4f},
archivePrefix = {arXiv},
       eprint = {2310.03791},
 primaryClass = {astro-ph.HE},
       adsurl = {https://ui.adsabs.harvard.edu/abs/2025ApJ...982..163S}
}

@ARTICLE{2025ApJ...987..170C,
       author = {{Chen}, Yuyang and {Gaensler}, B.~M. and {Clarke}, Tracy and {Peters}, Wendy and {Polisensky}, Emil and {Rose}, Kovi},
        title = "{Searching for Radio Transients with Inverted Spectra in Epoch 1 of VLASS and VCSS, and Identification of a Sample of Candidate Relativistic Nuclear Transients}",
      journal = {\apj},
         year = 2025,
        month = jul,
       volume = {987},
       number = {2},
          eid = {170},
        pages = {170},
          doi = {10.3847/1538-4357/add924},
archivePrefix = {arXiv},
       eprint = {2410.06210},
 primaryClass = {astro-ph.HE},
       adsurl = {https://ui.adsabs.harvard.edu/abs/2025ApJ...987..170C}
}

@ARTICLE{2025ApJS..277...50K,
       author = {{Kunert-Bajraszewska}, Magdalena and {Krauze}, Aleksandra and {Kimball}, Amy E. and {Stawarz}, {\L}ukasz and {Kharb}, Preeti and {Stern}, Daniel and {Mooley}, Kunal and {Nyland}, Kristina and {Kozie{\l}-Wierzbowska}, Dorota},
        title = "{VLASS-based Survey of Transition State Galaxies and Their Relationship to Compact Peaked-spectrum Radio Sources}",
      journal = {\apjs},
         year = 2025,
        month = apr,
       volume = {277},
       number = {2},
          eid = {50},
        pages = {50},
          doi = {10.3847/1538-4365/ada68f},
archivePrefix = {arXiv},
       eprint = {2412.07702},
 primaryClass = {astro-ph.GA},
       adsurl = {https://ui.adsabs.harvard.edu/abs/2025ApJS..277...50K}
}

@ARTICLE{2008ApJ...678L..13K,
       author = {{Komossa}, S. and {Zhou}, H. and {Wang}, T. and {Ajello}, M. and {Ge}, J. and {Greiner}, J. and {Lu}, H. and {Salvato}, M. and {Saxton}, R. and {Shan}, H. and {Xu}, D. and {Yuan}, W.},
        title = "{Discovery of Superstrong, Fading, Iron Line Emission and Double-peaked Balmer Lines of the Galaxy SDSS J095209.56+214313.3: The Light Echo of a Huge Flare}",
      journal = {\apjl},
         year = 2008,
        month = may,
       volume = {678},
       number = {1},
        pages = {L13},
          doi = {10.1086/588281},
archivePrefix = {arXiv},
       eprint = {0804.2670},
 primaryClass = {astro-ph},
       adsurl = {https://ui.adsabs.harvard.edu/abs/2008ApJ...678L..13K}
}

@ARTICLE{2012ApJ...749..115W,
       author = {{Wang}, Ting-Gui and {Zhou}, Hong-Yan and {Komossa}, S. and {Wang}, Hui-Yuan and {Yuan}, Weimin and {Yang}, Chenwei},
        title = "{Extreme Coronal Line Emitters: Tidal Disruption of Stars by Massive Black Holes in Galactic Nuclei?}",
      journal = {\apj},
         year = 2012,
        month = apr,
       volume = {749},
       number = {2},
          eid = {115},
        pages = {115},
          doi = {10.1088/0004-637X/749/2/115},
archivePrefix = {arXiv},
       eprint = {1202.1064},
 primaryClass = {astro-ph.HE},
       adsurl = {https://ui.adsabs.harvard.edu/abs/2012ApJ...749..115W}
}

@ARTICLE{2019PASP..131a8002B,
       author = {{Bellm}, Eric C. and {Kulkarni}, Shrinivas R. and {Graham}, Matthew J. and {Dekany}, Richard and {Smith}, Roger M. and {Riddle}, Reed and {Masci}, Frank J. and {Helou}, George and {Prince}, Thomas A. and {Adams}, Scott M. and {Barbarino}, C. and {Barlow}, Tom and {Bauer}, James and {Beck}, Ron and {Belicki}, Justin and {Biswas}, Rahul and {Blagorodnova}, Nadejda and {Bodewits}, Dennis and {Bolin}, Bryce and {Brinnel}, Valery and {Brooke}, Tim and {Bue}, Brian and {Bulla}, Mattia and {Burruss}, Rick and {Cenko}, S. Bradley and {Chang}, Chan-Kao and {Connolly}, Andrew and {Coughlin}, Michael and {Cromer}, John and {Cunningham}, Virginia and {De}, Kishalay and {Delacroix}, Alex and {Desai}, Vandana and {Duev}, Dmitry A. and {Eadie}, Gwendolyn and {Farnham}, Tony L. and {Feeney}, Michael and {Feindt}, Ulrich and {Flynn}, David and {Franckowiak}, Anna and {Frederick}, S. and {Fremling}, C. and {Gal-Yam}, Avishay and {Gezari}, Suvi and {Giomi}, Matteo and {Goldstein}, Daniel A. and {Golkhou}, V. Zach and {Goobar}, Ariel and {Groom}, Steven and {Hacopians}, Eugean and {Hale}, David and {Henning}, John and {Ho}, Anna Y.~Q. and {Hover}, David and {Howell}, Justin and {Hung}, Tiara and {Huppenkothen}, Daniela and {Imel}, David and {Ip}, Wing-Huen and {Ivezi{\'c}}, {\v{Z}}eljko and {Jackson}, Edward and {Jones}, Lynne and {Juric}, Mario and {Kasliwal}, Mansi M. and {Kaspi}, S. and {Kaye}, Stephen and {Kelley}, Michael S.~P. and {Kowalski}, Marek and {Kramer}, Emily and {Kupfer}, Thomas and {Landry}, Walter and {Laher}, Russ R. and {Lee}, Chien-De and {Lin}, Hsing Wen and {Lin}, Zhong-Yi and {Lunnan}, Ragnhild and {Giomi}, Matteo and {Mahabal}, Ashish and {Mao}, Peter and {Miller}, Adam A. and {Monkewitz}, Serge and {Murphy}, Patrick and {Ngeow}, Chow-Choong and {Nordin}, Jakob and {Nugent}, Peter and {Ofek}, Eran and {Patterson}, Maria T. and {Penprase}, Bryan and {Porter}, Michael and {Rauch}, Ludwig and {Rebbapragada}, Umaa and {Reiley}, Dan and {Rigault}, Mickael and {Rodriguez}, Hector and {van Roestel}, Jan and {Rusholme}, Ben and {van Santen}, Jakob and {Schulze}, S. and {Shupe}, David L. and {Singer}, Leo P. and {Soumagnac}, Maayane T. and {Stein}, Robert and {Surace}, Jason and {Sollerman}, Jesper and {Szkody}, Paula and {Taddia}, F. and {Terek}, Scott and {Van Sistine}, Angela and {van Velzen}, Sjoert and {Vestrand}, W. Thomas and {Walters}, Richard and {Ward}, Charlotte and {Ye}, Quan-Zhi and {Yu}, Po-Chieh and {Yan}, Lin and {Zolkower}, Jeffry},
        title = "{The Zwicky Transient Facility: System Overview, Performance, and First Results}",
      journal = {\pasp},
         year = 2019,
        month = jan,
       volume = {131},
       number = {995},
        pages = {018002},
          doi = {10.1088/1538-3873/aaecbe},
archivePrefix = {arXiv},
       eprint = {1902.01932},
 primaryClass = {astro-ph.IM},
       adsurl = {https://ui.adsabs.harvard.edu/abs/2019PASP..131a8002B}
}

@ARTICLE{2017PASP..129j4502K,
       author = {{Kochanek}, C.~S. and {Shappee}, B.~J. and {Stanek}, K.~Z. and {Holoien}, T.~W.-S. and {Thompson}, Todd A. and {Prieto}, J.~L. and {Dong}, Subo and {Shields}, J.~V. and {Will}, D. and {Britt}, C. and {Perzanowski}, D. and {Pojma{\'n}ski}, G.},
        title = "{The All-Sky Automated Survey for Supernovae (ASAS-SN) Light Curve Server v1.0}",
      journal = {\pasp},
         year = 2017,
        month = oct,
       volume = {129},
       number = {980},
        pages = {104502},
          doi = {10.1088/1538-3873/aa80d9},
archivePrefix = {arXiv},
       eprint = {1706.07060},
 primaryClass = {astro-ph.SR},
       adsurl = {https://ui.adsabs.harvard.edu/abs/2017PASP..129j4502K}
}

@ARTICLE{2018PASP..130f4505T,
       author = {{Tonry}, J.~L. and {Denneau}, L. and {Heinze}, A.~N. and {Stalder}, B. and {Smith}, K.~W. and {Smartt}, S.~J. and {Stubbs}, C.~W. and {Weiland}, H.~J. and {Rest}, A.},
        title = "{ATLAS: A High-cadence All-sky Survey System}",
      journal = {\pasp},
         year = 2018,
        month = jun,
       volume = {130},
       number = {988},
        pages = {064505},
          doi = {10.1088/1538-3873/aabadf},
archivePrefix = {arXiv},
       eprint = {1802.00879},
 primaryClass = {astro-ph.IM},
       adsurl = {https://ui.adsabs.harvard.edu/abs/2018PASP..130f4505T}
}

@ARTICLE{2016A&A...595A...1G,
       author = {{Gaia Collaboration} and {Prusti}, T. and {de Bruijne}, J.~H.~J. and {Brown}, A.~G.~A. and {Vallenari}, A. and {Babusiaux}, C. and {Bailer-Jones}, C.~A.~L. and {Bastian}, U. and {Biermann}, M. and {Evans}, D.~W. and {Eyer}, L. and {Jansen}, F. and {Jordi}, C. and {Klioner}, S.~A. and {Lammers}, U. and {Lindegren}, L. and {Luri}, X. and {Mignard}, F. and {Milligan}, D.~J. and {Panem}, C. and {Poinsignon}, V. and {Pourbaix}, D. and {Randich}, S. and {Sarri}, G. and {Sartoretti}, P. and {Siddiqui}, H.~I. and {Soubiran}, C. and {Valette}, V. and {van Leeuwen}, F. and {Walton}, N.~A. and {Aerts}, C. and {Arenou}, F. and {Cropper}, M. and {Drimmel}, R. and {H{\o}g}, E. and {Katz}, D. and {Lattanzi}, M.~G. and {O'Mullane}, W. and {Grebel}, E.~K. and {Holland}, A.~D. and {Huc}, C. and {Passot}, X. and {Bramante}, L. and {Cacciari}, C. and {Casta{\~n}eda}, J. and {Chaoul}, L. and {Cheek}, N. and {De Angeli}, F. and {Fabricius}, C. and {Guerra}, R. and {Hern{\'a}ndez}, J. and {Jean-Antoine-Piccolo}, A. and {Masana}, E. and {Messineo}, R. and {Mowlavi}, N. and {Nienartowicz}, K. and {Ord{\'o}{\~n}ez-Blanco}, D. and {Panuzzo}, P. and {Portell}, J. and {Richards}, P.~J. and {Riello}, M. and {Seabroke}, G.~M. and {Tanga}, P. and {Th{\'e}venin}, F. and {Torra}, J. and {Els}, S.~G. and {Gracia-Abril}, G. and {Comoretto}, G. and {Garcia-Reinaldos}, M. and {Lock}, T. and {Mercier}, E. and {Altmann}, M. and {Andrae}, R. and {Astraatmadja}, T.~L. and {Bellas-Velidis}, I. and {Benson}, K. and {Berthier}, J. and {Blomme}, R. and {Busso}, G. and {Carry}, B. and {Cellino}, A. and {Clementini}, G. and {Cowell}, S. and {Creevey}, O. and {Cuypers}, J. and {Davidson}, M. and {De Ridder}, J. and {de Torres}, A. and {Delchambre}, L. and {Dell'Oro}, A. and {Ducourant}, C. and {Fr{\'e}mat}, Y. and {Garc{\'\i}a-Torres}, M. and {Gosset}, E. and {Halbwachs}, J.-L. and {Hambly}, N.~C. and {Harrison}, D.~L. and {Hauser}, M. and {Hestroffer}, D. and {Hodgkin}, S.~T. and {Huckle}, H.~E. and {Hutton}, A. and {Jasniewicz}, G. and {Jordan}, S. and {Kontizas}, M. and {Korn}, A.~J. and {Lanzafame}, A.~C. and {Manteiga}, M. and {Moitinho}, A. and {Muinonen}, K. and {Osinde}, J. and {Pancino}, E. and {Pauwels}, T. and {Petit}, J.-M. and {Recio-Blanco}, A. and {Robin}, A.~C. and {Sarro}, L.~M. and {Siopis}, C. and {Smith}, M. and {Smith}, K.~W. and {Sozzetti}, A. and {Thuillot}, W. and {van Reeven}, W. and {Viala}, Y. and {Abbas}, U. and {Abreu Aramburu}, A. and {Accart}, S. and {Aguado}, J.~J. and {Allan}, P.~M. and {Allasia}, W. and {Altavilla}, G. and {{\'A}lvarez}, M.~A. and {Alves}, J. and {Anderson}, R.~I. and {Andrei}, A.~H. and {Anglada Varela}, E. and {Antiche}, E. and {Antoja}, T. and {Ant{\'o}n}, S. and {Arcay}, B. and {Atzei}, A. and {Ayache}, L. and {Bach}, N. and {Baker}, S.~G. and {Balaguer-N{\'u}{\~n}ez}, L. and {Barache}, C. and {Barata}, C. and {Barbier}, A. and {Barblan}, F. and {Baroni}, M. and {Barrado y Navascu{\'e}s}, D. and {Barros}, M. and {Barstow}, M.~A. and {Becciani}, U. and {Bellazzini}, M. and {Bellei}, G. and {Bello Garc{\'\i}a}, A. and {Belokurov}, V. and {Bendjoya}, P. and {Berihuete}, A. and {Bianchi}, L. and {Bienaym{\'e}}, O. and {Billebaud}, F. and {Blagorodnova}, N. and {Blanco-Cuaresma}, S. and {Boch}, T. and {Bombrun}, A. and {Borrachero}, R. and {Bouquillon}, S. and {Bourda}, G. and {Bouy}, H. and {Bragaglia}, A. and {Breddels}, M.~A. and {Brouillet}, N. and {Br{\"u}semeister}, T. and {Bucciarelli}, B. and {Budnik}, F. and {Burgess}, P. and {Burgon}, R. and {Burlacu}, A. and {Busonero}, D. and {Buzzi}, R. and {Caffau}, E. and {Cambras}, J. and {Campbell}, H. and {Cancelliere}, R. and {Cantat-Gaudin}, T. and {Carlucci}, T. and {Carrasco}, J.~M. and {Castellani}, M. and {Charlot}, P. and {Charnas}, J. and {Charvet}, P. and {Chassat}, F. and {Chiavassa}, A. and {Clotet}, M. and {Cocozza}, G. and {Collins}, R.~S. and {Collins}, P. and {Costigan}, G.},
        title = "{The Gaia mission}",
      journal = {\aap},
         year = 2016,
        month = nov,
       volume = {595},
          eid = {A1},
        pages = {A1},
          doi = {10.1051/0004-6361/201629272},
archivePrefix = {arXiv},
       eprint = {1609.04153},
 primaryClass = {astro-ph.IM},
       adsurl = {https://ui.adsabs.harvard.edu/abs/2016A&A...595A...1G}
}

@ARTICLE{2018MNRAS.481..307K,
       author = {{Kostrzewa-Rutkowska}, Z. and {Jonker}, P.~G. and {Hodgkin}, S.~T. and {Wyrzykowski}, {\L}. and {Fraser}, M. and {Harrison}, D.~L. and {Rixon}, G. and {Yoldas}, A. and {van Leeuwen}, F. and {Delgado}, A. and {van Leeuwen}, M. and {Koposov}, S.~E.},
        title = "{Gaia transients in galactic nuclei}",
      journal = {\mnras},
         year = 2018,
        month = nov,
       volume = {481},
       number = {1},
        pages = {307-323},
          doi = {10.1093/mnras/sty2221},
archivePrefix = {arXiv},
       eprint = {1808.03984},
 primaryClass = {astro-ph.GA},
       adsurl = {https://ui.adsabs.harvard.edu/abs/2018MNRAS.481..307K}
}

@ARTICLE{2021A&A...652A..76H,
       author = {{Hodgkin}, S.~T. and {Harrison}, D.~L. and {Breedt}, E. and {Wevers}, T. and {Rixon}, G. and {Delgado}, A. and {Yoldas}, A. and {Kostrzewa-Rutkowska}, Z. and {Wyrzykowski}, {\L}. and {van Leeuwen}, M. and {Blagorodnova}, N. and {Campbell}, H. and {Eappachen}, D. and {Fraser}, M. and {Ihanec}, N. and {Koposov}, S.~E. and {Kruszy{\'n}ska}, K. and {Marton}, G. and {Rybicki}, K.~A. and {Brown}, A.~G.~A. and {Burgess}, P.~W. and {Busso}, G. and {Cowell}, S. and {De Angeli}, F. and {Diener}, C. and {Evans}, D.~W. and {Gilmore}, G. and {Holland}, G. and {Jonker}, P.~G. and {van Leeuwen}, F. and {Mignard}, F. and {Osborne}, P.~J. and {Portell}, J. and {Prusti}, T. and {Richards}, P.~J. and {Riello}, M. and {Seabroke}, G.~M. and {Walton}, N.~A. and {{\'A}brah{\'a}m}, P. and {Altavilla}, G. and {Baker}, S.~G. and {Bastian}, U. and {O'Brien}, P. and {de Bruijne}, J. and {Butterley}, T. and {Carrasco}, J.~M. and {Casta{\~n}eda}, J. and {Clark}, J.~S. and {Clementini}, G. and {Copperwheat}, C.~M. and {Cropper}, M. and {Damljanovic}, G. and {Davidson}, M. and {Davis}, C.~J. and {Dennefeld}, M. and {Dhillon}, V.~S. and {Dolding}, C. and {Dominik}, M. and {Esquej}, P. and {Eyer}, L. and {Fabricius}, C. and {Fridman}, M. and {Froebrich}, D. and {Garralda}, N. and {Gomboc}, A. and {Gonz{\'a}lez-Vidal}, J.~J. and {Guerra}, R. and {Hambly}, N.~C. and {Hardy}, L.~K. and {Holl}, B. and {Hourihane}, A. and {Japelj}, J. and {Kann}, D.~A. and {Kiss}, C. and {Knigge}, C. and {Kolb}, U. and {Komossa}, S. and {K{\'o}sp{\'a}l}, {\'A}. and {Kov{\'a}cs}, G. and {Kun}, M. and {Leto}, G. and {Lewis}, F. and {Littlefair}, S.~P. and {Mahabal}, A.~A. and {Mundell}, C.~G. and {Nagy}, Z. and {Padeletti}, D. and {Palaversa}, L. and {Pigulski}, A. and {Pretorius}, M.~L. and {van Reeven}, W. and {Ribeiro}, V.~A.~R.~M. and {Roelens}, M. and {Rowell}, N. and {Schartel}, N. and {Scholz}, A. and {Schwope}, A. and {Sip{\H{o}}cz}, B.~M. and {Smartt}, S.~J. and {Smith}, M.~D. and {Serraller}, I. and {Steeghs}, D. and {Sullivan}, M. and {Szabados}, L. and {Szegedi-Elek}, E. and {Tisserand}, P. and {Tomasella}, L. and {van Velzen}, S. and {Whitelock}, P.~A. and {Wilson}, R.~W. and {Young}, D.~R.},
        title = "{Gaia Early Data Release 3. Gaia photometric science alerts}",
      journal = {\aap},
         year = 2021,
        month = aug,
       volume = {652},
          eid = {A76},
        pages = {A76},
          doi = {10.1051/0004-6361/202140735},
archivePrefix = {arXiv},
       eprint = {2106.01394},
 primaryClass = {astro-ph.IM},
       adsurl = {https://ui.adsabs.harvard.edu/abs/2021A&A...652A..76H}
}

@ARTICLE{2020MNRAS.498.2167K,
       author = {{Kool}, E.~C. and {Reynolds}, T.~M. and {Mattila}, S. and {Kankare}, E. and {P{\'e}rez-Torres}, M.~A. and {Efstathiou}, A. and {Ryder}, S. and {Romero-Ca{\~n}izales}, C. and {Lu}, W. and {Heikkil{\"a}}, T. and {Anderson}, G.~E. and {Berton}, M. and {Bright}, J. and {Cannizzaro}, G. and {Eappachen}, D. and {Fraser}, M. and {Gromadzki}, M. and {Jonker}, P.~G. and {Kuncarayakti}, H. and {Lundqvist}, P. and {Maeda}, K. and {McDermid}, R.~M. and {Medling}, A.~M. and {Moran}, S. and {Reguitti}, A. and {Shahbandeh}, M. and {Tsygankov}, S. and {U}, V. and {Wevers}, T.},
        title = "{AT 2017gbl: a dust obscured TDE candidate in a luminous infrared galaxy}",
      journal = {\mnras},
         year = 2020,
        month = oct,
       volume = {498},
       number = {2},
        pages = {2167-2195},
          doi = {10.1093/mnras/staa2351},
archivePrefix = {arXiv},
       eprint = {2006.01518},
 primaryClass = {astro-ph.HE},
       adsurl = {https://ui.adsabs.harvard.edu/abs/2020MNRAS.498.2167K}
}

@ARTICLE{2020A&A...641A...6P,
       author = {{Planck Collaboration} and {Aghanim}, N. and {Akrami}, Y. and {Ashdown}, M. and {Aumont}, J. and {Baccigalupi}, C. and {Ballardini}, M. and {Banday}, A.~J. and {Barreiro}, R.~B. and {Bartolo}, N. and {Basak}, S. and {Battye}, R. and {Benabed}, K. and {Bernard}, J.-P. and {Bersanelli}, M. and {Bielewicz}, P. and {Bock}, J.~J. and {Bond}, J.~R. and {Borrill}, J. and {Bouchet}, F.~R. and {Boulanger}, F. and {Bucher}, M. and {Burigana}, C. and {Butler}, R.~C. and {Calabrese}, E. and {Cardoso}, J.-F. and {Carron}, J. and {Challinor}, A. and {Chiang}, H.~C. and {Chluba}, J. and {Colombo}, L.~P.~L. and {Combet}, C. and {Contreras}, D. and {Crill}, B.~P. and {Cuttaia}, F. and {de Bernardis}, P. and {de Zotti}, G. and {Delabrouille}, J. and {Delouis}, J.-M. and {Di Valentino}, E. and {Diego}, J.~M. and {Dor{\'e}}, O. and {Douspis}, M. and {Ducout}, A. and {Dupac}, X. and {Dusini}, S. and {Efstathiou}, G. and {Elsner}, F. and {En{\ss}lin}, T.~A. and {Eriksen}, H.~K. and {Fantaye}, Y. and {Farhang}, M. and {Fergusson}, J. and {Fernandez-Cobos}, R. and {Finelli}, F. and {Forastieri}, F. and {Frailis}, M. and {Fraisse}, A.~A. and {Franceschi}, E. and {Frolov}, A. and {Galeotta}, S. and {Galli}, S. and {Ganga}, K. and {G{\'e}nova-Santos}, R.~T. and {Gerbino}, M. and {Ghosh}, T. and {Gonz{\'a}lez-Nuevo}, J. and {G{\'o}rski}, K.~M. and {Gratton}, S. and {Gruppuso}, A. and {Gudmundsson}, J.~E. and {Hamann}, J. and {Handley}, W. and {Hansen}, F.~K. and {Herranz}, D. and {Hildebrandt}, S.~R. and {Hivon}, E. and {Huang}, Z. and {Jaffe}, A.~H. and {Jones}, W.~C. and {Karakci}, A. and {Keih{\"a}nen}, E. and {Keskitalo}, R. and {Kiiveri}, K. and {Kim}, J. and {Kisner}, T.~S. and {Knox}, L. and {Krachmalnicoff}, N. and {Kunz}, M. and {Kurki-Suonio}, H. and {Lagache}, G. and {Lamarre}, J.-M. and {Lasenby}, A. and {Lattanzi}, M. and {Lawrence}, C.~R. and {Le Jeune}, M. and {Lemos}, P. and {Lesgourgues}, J. and {Levrier}, F. and {Lewis}, A. and {Liguori}, M. and {Lilje}, P.~B. and {Lilley}, M. and {Lindholm}, V. and {L{\'o}pez-Caniego}, M. and {Lubin}, P.~M. and {Ma}, Y.-Z. and {Mac{\'\i}as-P{\'e}rez}, J.~F. and {Maggio}, G. and {Maino}, D. and {Mandolesi}, N. and {Mangilli}, A. and {Marcos-Caballero}, A. and {Maris}, M. and {Martin}, P.~G. and {Martinelli}, M. and {Mart{\'\i}nez-Gonz{\'a}lez}, E. and {Matarrese}, S. and {Mauri}, N. and {McEwen}, J.~D. and {Meinhold}, P.~R. and {Melchiorri}, A. and {Mennella}, A. and {Migliaccio}, M. and {Millea}, M. and {Mitra}, S. and {Miville-Desch{\^e}nes}, M.-A. and {Molinari}, D. and {Montier}, L. and {Morgante}, G. and {Moss}, A. and {Natoli}, P. and {N{\o}rgaard-Nielsen}, H.~U. and {Pagano}, L. and {Paoletti}, D. and {Partridge}, B. and {Patanchon}, G. and {Peiris}, H.~V. and {Perrotta}, F. and {Pettorino}, V. and {Piacentini}, F. and {Polastri}, L. and {Polenta}, G. and {Puget}, J.-L. and {Rachen}, J.~P. and {Reinecke}, M. and {Remazeilles}, M. and {Renzi}, A. and {Rocha}, G. and {Rosset}, C. and {Roudier}, G. and {Rubi{\~n}o-Mart{\'\i}n}, J.~A. and {Ruiz-Granados}, B. and {Salvati}, L. and {Sandri}, M. and {Savelainen}, M. and {Scott}, D. and {Shellard}, E.~P.~S. and {Sirignano}, C. and {Sirri}, G. and {Spencer}, L.~D. and {Sunyaev}, R. and {Suur-Uski}, A.-S. and {Tauber}, J.~A. and {Tavagnacco}, D. and {Tenti}, M. and {Toffolatti}, L. and {Tomasi}, M. and {Trombetti}, T. and {Valenziano}, L. and {Valiviita}, J. and {Van Tent}, B. and {Vibert}, L. and {Vielva}, P. and {Villa}, F. and {Vittorio}, N. and {Wandelt}, B.~D. and {Wehus}, I.~K. and {White}, M. and {White}, S.~D.~M. and {Zacchei}, A. and {Zonca}, A.},
        title = "{Planck 2018 results. VI. Cosmological parameters}",
      journal = {\aap},
         year = 2020,
        month = sep,
       volume = {641},
          eid = {A6},
        pages = {A6},
          doi = {10.1051/0004-6361/201833910},
archivePrefix = {arXiv},
       eprint = {1807.06209},
 primaryClass = {astro-ph.CO},
       adsurl = {https://ui.adsabs.harvard.edu/abs/2020A&A...641A...6P}
}

@ARTICLE{2011ApJ...737..103S,
       author = {{Schlafly}, Edward F. and {Finkbeiner}, Douglas P.},
        title = "{Measuring Reddening with Sloan Digital Sky Survey Stellar Spectra and Recalibrating SFD}",
      journal = {\apj},
         year = 2011,
        month = aug,
       volume = {737},
       number = {2},
          eid = {103},
        pages = {103},
          doi = {10.1088/0004-637X/737/2/103},
archivePrefix = {arXiv},
       eprint = {1012.4804},
 primaryClass = {astro-ph.GA},
       adsurl = {https://ui.adsabs.harvard.edu/abs/2011ApJ...737..103S}
}

@ARTICLE{2019ApJ...883...31F,
       author = {{Frederick}, Sara and {Gezari}, Suvi and {Graham}, Matthew J. and {Cenko}, S. Bradley and {van Velzen}, Sjoert and {Stern}, Daniel and {Blagorodnova}, Nadejda and {Kulkarni}, Shrinivas R. and {Yan}, Lin and {De}, Kishalay and {Fremling}, U. Christoffer and {Hung}, Tiara and {Kara}, Erin and {Shupe}, David L. and {Ward}, Charlotte and {Bellm}, Eric C. and {Dekany}, Richard and {Duev}, Dmitry A. and {Feindt}, Ulrich and {Giomi}, Matteo and {Kupfer}, Thomas and {Laher}, Russ R. and {Masci}, Frank J. and {Miller}, Adam A. and {Neill}, James D. and {Ngeow}, Chow-Choong and {Patterson}, Maria T. and {Porter}, Michael and {Rusholme}, Ben and {Sollerman}, Jesper and {Walters}, Richard},
        title = "{A New Class of Changing-look LINERs}",
      journal = {\apj},
         year = 2019,
        month = sep,
       volume = {883},
       number = {1},
          eid = {31},
        pages = {31},
          doi = {10.3847/1538-4357/ab3a38},
archivePrefix = {arXiv},
       eprint = {1904.10973},
 primaryClass = {astro-ph.HE},
       adsurl = {https://ui.adsabs.harvard.edu/abs/2019ApJ...883...31F}
}

@ARTICLE{2025MNRAS.540..871C,
       author = {{Clark}, Peter and {Callow}, Joseph and {Graur}, Or and {Greenwell}, Claire and {Hu}, Lei and {Aguilar}, Jessica and {Ahlen}, Steven and {Bianchi}, Davide and {Brooks}, David and {Claybaugh}, Todd and {Dawson}, Kyle and {de la Macorra}, Axel and {Doel}, Peter and {Gontcho A Gontcho}, Satya and {Gutierrez}, Gaston and {Honscheid}, Klaus and {Juneau}, Stephanie and {Kehoe}, Robert and {Kisner}, Theodore and {Kremin}, Anthony and {Landriau}, Martin and {Le Guillou}, Laurent and {Meisner}, Aaron and {Miquel}, Ramon and {Moustakas}, John and {P{\'e}rez-R{\`a}fols}, Ignasi and {Sanchez}, Eusebio and {Schubnell}, Michael and {Sprayberry}, David and {Tarl{\'e}}, Gregory and {Weaver}, Benjamin A. and {Zou}, Hu},
        title = "{AT 2018dyk: tidal disruption event or active galactic nucleus? Follow-up observations of an extreme coronal line emitter with the Dark Energy Spectroscopic Instrument}",
      journal = {\mnras},
         year = 2025,
        month = jun,
       volume = {540},
       number = {1},
        pages = {871-906},
          doi = {10.1093/mnras/staf724},
archivePrefix = {arXiv},
       eprint = {2502.04080},
 primaryClass = {astro-ph.HE},
       adsurl = {https://ui.adsabs.harvard.edu/abs/2025MNRAS.540..871C}
}

@ARTICLE{2022MNRAS.517...76O,
       author = {{Onori}, F. and {Cannizzaro}, G. and {Jonker}, P.~G. and {Kim}, M. and {Nicholl}, M. and {Mattila}, S. and {Reynolds}, T.~M. and {Fraser}, M. and {Wevers}, T. and {Brocato}, E. and {Anderson}, J.~P. and {Carini}, R. and {Charalampopoulos}, P. and {Clark}, P. and {Gromadzki}, M. and {Guti{\'e}rrez}, C.~P. and {Ihanec}, N. and {Inserra}, C. and {Lawrence}, A. and {Leloudas}, G. and {Lundqvist}, P. and {M{\"u}ller-Bravo}, T.~E. and {Piranomonte}, S. and {Pursiainen}, M. and {Rybicki}, K.~A. and {Somero}, A. and {Young}, D.~R. and {Chambers}, K.~C. and {Gao}, H. and {de Boer}, T.~J.~L. and {Magnier}, E.~A.},
        title = "{The nuclear transient AT 2017gge: a tidal disruption event in a dusty and gas-rich environment and the awakening of a dormant SMBH}",
      journal = {\mnras},
         year = 2022,
        month = nov,
       volume = {517},
       number = {1},
        pages = {76-98},
          doi = {10.1093/mnras/stac2673},
archivePrefix = {arXiv},
       eprint = {2206.00049},
 primaryClass = {astro-ph.HE},
       adsurl = {https://ui.adsabs.harvard.edu/abs/2022MNRAS.517...76O}
}

@ARTICLE{2021NatAs...5..491H,
       author = {{Horesh}, A. and {Cenko}, S.~B. and {Arcavi}, I.},
        title = "{Delayed radio flares from a tidal disruption event}",
      journal = {Nature Astronomy},
         year = 2021,
        month = may,
       volume = {5},
        pages = {491-497},
          doi = {10.1038/s41550-021-01300-8},
archivePrefix = {arXiv},
       eprint = {2102.11290},
 primaryClass = {astro-ph.HE},
       adsurl = {https://ui.adsabs.harvard.edu/abs/2021NatAs...5..491H}
}

@ARTICLE{2024ApJ...973..104D,
       author = {{Dykaar}, Hannah and {Drout}, Maria R. and {Gaensler}, B.~M. and {Kaplan}, David L. and {Murphy}, Tara and {Horesh}, Assaf and {Anumarlapudi}, Akash and {Dobie}, Dougal and {Driessen}, Laura N. and {Lenc}, Emil and {Stewart}, Adam J.},
        title = "{An Untargeted Search for Radio-emitting Tidal Disruption Events in the VAST Pilot Survey}",
      journal = {\apj},
         year = 2024,
        month = oct,
       volume = {973},
       number = {2},
          eid = {104},
        pages = {104},
          doi = {10.3847/1538-4357/ad5a98},
archivePrefix = {arXiv},
       eprint = {2406.08371},
 primaryClass = {astro-ph.HE},
       adsurl = {https://ui.adsabs.harvard.edu/abs/2024ApJ...973..104D}
}

@ARTICLE{2022ApJ...929..184S,
       author = {{Somalwar}, Jean J. and {Ravi}, Vikram and {Dong}, Dillon and {Graham}, Matthew and {Hallinan}, Gregg and {Law}, Casey and {Lu}, Wenbin and {Myers}, Steven T.},
        title = "{The Nascent Milliquasar VT J154843.06+220812.6: Tidal Disruption Event or Extreme Accretion State Change?}",
      journal = {\apj},
         year = 2022,
        month = apr,
       volume = {929},
       number = {2},
          eid = {184},
        pages = {184},
          doi = {10.3847/1538-4357/ac5e29},
archivePrefix = {arXiv},
       eprint = {2108.12431},
 primaryClass = {astro-ph.HE},
       adsurl = {https://ui.adsabs.harvard.edu/abs/2022ApJ...929..184S}
}

@ARTICLE{2025A&A...704A...3K,
       author = {{Kunert-Bajraszewska}, M. and {Kozie{\l}-Wierzbowska}, D. and {Stern}, D. and {Krauze}, A. and {Zafar}, N. and {Connor}, T. and {Graham}, M.~J.},
        title = "{Identifying tidal disruption events among radio transient galaxies}",
      journal = {\aap},
         year = 2025,
        month = nov,
       volume = {704},
          eid = {A3},
        pages = {A3},
          doi = {10.1051/0004-6361/202555038},
archivePrefix = {arXiv},
       eprint = {2510.01773},
 primaryClass = {astro-ph.HE},
       adsurl = {https://ui.adsabs.harvard.edu/abs/2025A&A...704A...3K}
}

@ARTICLE{2020ApJ...905...74N,
       author = {{Nyland}, Kristina and {Dong}, Dillon Z. and {Patil}, Pallavi and {Lacy}, Mark and {van Velzen}, Sjoert and {Kimball}, Amy E. and {Sarbadhicary}, Sumit K. and {Hallinan}, Gregg and {Baldassare}, Vivienne and {Clarke}, Tracy E. and {Goulding}, Andy D. and {Greene}, Jenny and {Hughes}, Andrew and {Kassim}, Namir and {Kunert-Bajraszewska}, Magdalena and {Maccarone}, Thomas J. and {Mooley}, Kunal and {Mukherjee}, Dipanjan and {Peters}, Wendy and {Petrov}, Leonid and {Polisensky}, Emil and {Rujopakarn}, Wiphu and {Whittle}, Mark and {Vaccari}, Mattia},
        title = "{Quasars That Have Transitioned from Radio-quiet to Radio-loud on Decadal Timescales Revealed by VLASS and FIRST}",
      journal = {\apj},
         year = 2020,
        month = dec,
       volume = {905},
       number = {1},
          eid = {74},
        pages = {74},
          doi = {10.3847/1538-4357/abc341},
archivePrefix = {arXiv},
       eprint = {2011.08872},
 primaryClass = {astro-ph.GA},
       adsurl = {https://ui.adsabs.harvard.edu/abs/2020ApJ...905...74N}
}

@ARTICLE{2026MNRAS.549ag887C,
       author = {{Clark}, Peter and {Callow}, Joseph and {Graur}, Or and {Filippenko}, Alexei V. and {Brink}, Thomas G. and {Zheng}, WeiKang and {Aguilar}, Jessica and {Ahlen}, Steven and {BenZvi}, Segev and {Bianchi}, Davide and {Brooks}, David and {Claybaugh}, Todd and {Cuceu}, Andrei and {de la Macorra}, Axel and {Dey}, Arjun and {Doel}, Peter and {Fawcett}, Victoria A. and {Forero-Romero}, Jaime E. and {Gazta{\~n}aga}, Enrique and {Gontcho}, Satya Gontcho A. and {Gutierrez}, Gaston and {Ishak}, Mustapha and {Jimenez}, Jorge and {Joyce}, Dick and {Juneau}, Stephanie and {Kisner}, Theodore and {Kremin}, Anthony and {Landriau}, Martin and {Le Guillou}, Laurent and {Manera}, Marc and {Meisner}, Aaron and {Miquel}, Ramon and {Moustakas}, John and {Nadathur}, Seshadri and {Percival}, Will J. and {P{\'e}rez-R{\`a}fols}, Ignasi and {Prada}, Francisco and {Rossi}, Graziano and {Sanchez}, Eusebio and {Schlegel}, David and {Schubnell}, Michael and {Silber}, Joseph Harry and {Sprayberry}, David and {Tarl{\'e}}, Gregory and {Weaver}, Benjamin A. and {Zhou}, Rongpu and {Zou}, Hu},
        title = "{Early results in the search for extreme coronal line emitters with the Dark Energy Spectroscopic Instrument}",
      journal = {\mnras},
         year = 2026,
        month = jul,
       volume = {549},
       number = {4},
          eid = {stag887},
        pages = {stag887},
          doi = {10.1093/mnras/stag887},
archivePrefix = {arXiv},
       eprint = {2601.20964},
 primaryClass = {astro-ph.HE},
       adsurl = {https://ui.adsabs.harvard.edu/abs/2026MNRAS.549ag887C}
}

@ARTICLE{2025MNRAS.539..231C,
       author = {{Callow}, J. and {Graur}, O. and {Clark}, P. and {Kim}, A.~G. and {O'Connor}, B. and {Aguilar}, J. and {Ahlen}, S. and {Bianchi}, D. and {Brooks}, D. and {de la Macorra}, A. and {Dey}, A. and {Doel}, P. and {Forero-Romero}, J.~E. and {Gazta{\~n}aga}, E. and {Gontcho A Gontcho}, S. and {Gutierrez}, G. and {Kehoe}, R. and {Lambert}, A. and {Landriau}, M. and {Le Guillou}, L. and {Meisner}, A. and {Miquel}, R. and {Moustakas}, J. and {Prada}, F. and {P{\'e}rez-R{\`a}fols}, I. and {Rossi}, G. and {Sanchez}, E. and {Schubnell}, M. and {Seo}, H. and {Sprayberry}, D. and {Tarl{\'e}}, G. and {Weaver}, B.~A. and {Zou}, H.},
        title = "{The rate of extreme coronal line emitters in the Baryon Oscillation Spectroscopic Survey LOWZ sample}",
      journal = {\mnras},
         year = 2025,
        month = may,
       volume = {539},
       number = {1},
        pages = {231-245},
          doi = {10.1093/mnras/staf496},
archivePrefix = {arXiv},
       eprint = {2501.14022},
 primaryClass = {astro-ph.HE},
       adsurl = {https://ui.adsabs.harvard.edu/abs/2025MNRAS.539..231C}
}

@ARTICLE{2024MNRAS.535.1095C,
       author = {{Callow}, J. and {Graur}, O. and {Clark}, P. and {Palmese}, A. and {Aguilar}, J. and {Ahlen}, S. and {BenZvi}, S. and {Brooks}, D. and {Claybaugh}, T. and {de la Macorra}, A. and {Doel}, P. and {Forero-Romero}, J.~E. and {Gazta{\~n}aga}, E. and {Gontcho A Gontcho}, S. and {Lambert}, A. and {Landriau}, M. and {Manera}, M. and {Meisner}, A. and {Miquel}, R. and {Moustakas}, J. and {Nie}, J. and {Poppett}, C. and {Prada}, F. and {Rezaie}, M. and {Rossi}, G. and {Sanchez}, E. and {Silber}, J. and {Tarl{\'e}}, G. and {Weaver}, B.~A. and {Zhou}, Z.},
        title = "{The rate of extreme coronal line emitting galaxies in the Sloan Digital Sky Survey and their relation to tidal disruption events}",
      journal = {\mnras},
         year = 2024,
        month = nov,
       volume = {535},
       number = {1},
        pages = {1095-1122},
          doi = {10.1093/mnras/stae2384},
archivePrefix = {arXiv},
       eprint = {2402.16951},
 primaryClass = {astro-ph.HE},
       adsurl = {https://ui.adsabs.harvard.edu/abs/2024MNRAS.535.1095C}
}

@ARTICLE{2024MNRAS.528.7076C,
       author = {{Clark}, Peter and {Graur}, Or and {Callow}, Joseph and {Aguilar}, Jessica and {Ahlen}, Steven and {Anderson}, Joseph P. and {Berger}, Edo and {M{\"u}ller-Bravo}, Tom{\'a}s E. and {Brink}, Thomas G. and {Brooks}, David and {Chen}, Ting-Wan and {Claybaugh}, Todd and {de la Macorra}, Axel and {Doel}, Peter and {Filippenko}, Alexei V. and {Forero-Romero}, Jamie E. and {Gomez}, Sebastian and {Gromadzki}, Mariusz and {Honscheid}, Klaus and {Inserra}, Cosimo and {Kisner}, Theodore and {Landriau}, Martin and {Makrygianni}, Lydia and {Manera}, Marc and {Meisner}, Aaron and {Miquel}, Ramon and {Moustakas}, John and {Nicholl}, Matt and {Nie}, Jundan and {Onori}, Francesca and {Palmese}, Antonella and {Poppett}, Claire and {Reynolds}, Thomas and {Rezaie}, Mehdi and {Rossi}, Graziano and {Sanchez}, Eusebio and {Schubnell}, Michael and {Tarl{\'e}}, Gregory and {Weaver}, Benjamin A. and {Wevers}, Thomas and {Young}, David R. and {Zheng}, WeiKang and {Zhou}, Zhimin},
        title = "{Long-term follow-up observations of extreme coronal line emitting galaxies}",
      journal = {\mnras},
         year = 2024,
        month = mar,
       volume = {528},
       number = {4},
        pages = {7076-7102},
          doi = {10.1093/mnras/stae460},
archivePrefix = {arXiv},
       eprint = {2307.03182},
 primaryClass = {astro-ph.HE},
       adsurl = {https://ui.adsabs.harvard.edu/abs/2024MNRAS.528.7076C}
}

@ARTICLE{2013ApJ...774...46Y,
       author = {{Yang}, Chen-Wei and {Wang}, Ting-Gui and {Ferland}, Gary and {Yuan}, Weimin and {Zhou}, Hong-Yan and {Jiang}, Peng},
        title = "{Long-term Spectral Evolution of Tidal Disruption Candidates Selected by Strong Coronal Lines}",
      journal = {\apj},
         year = 2013,
        month = sep,
       volume = {774},
       number = {1},
          eid = {46},
        pages = {46},
          doi = {10.1088/0004-637X/774/1/46},
archivePrefix = {arXiv},
       eprint = {1307.3313},
 primaryClass = {astro-ph.CO},
       adsurl = {https://ui.adsabs.harvard.edu/abs/2013ApJ...774...46Y}
}

@ARTICLE{2014ApJ...788...48S,
       author = {{Shappee}, B.~J. and {Prieto}, J.~L. and {Grupe}, D. and {Kochanek}, C.~S. and {Stanek}, K.~Z. and {De Rosa}, G. and {Mathur}, S. and {Zu}, Y. and {Peterson}, B.~M. and {Pogge}, R.~W. and {Komossa}, S. and {Im}, M. and {Jencson}, J. and {Holoien}, T.~W.-S. and {Basu}, U. and {Beacom}, J.~F. and {Szczygie{\l}}, D.~M. and {Brimacombe}, J. and {Adams}, S. and {Campillay}, A. and {Choi}, C. and {Contreras}, C. and {Dietrich}, M. and {Dubberley}, M. and {Elphick}, M. and {Foale}, S. and {Giustini}, M. and {Gonzalez}, C. and {Hawkins}, E. and {Howell}, D.~A. and {Hsiao}, E.~Y. and {Koss}, M. and {Leighly}, K.~M. and {Morrell}, N. and {Mudd}, D. and {Mullins}, D. and {Nugent}, J.~M. and {Parrent}, J. and {Phillips}, M.~M. and {Pojmanski}, G. and {Rosing}, W. and {Ross}, R. and {Sand}, D. and {Terndrup}, D.~M. and {Valenti}, S. and {Walker}, Z. and {Yoon}, Y.},
        title = "{The Man behind the Curtain: X-Rays Drive the UV through NIR Variability in the 2013 Active Galactic Nucleus Outburst in NGC 2617}",
      journal = {\apj},
         year = 2014,
        month = jun,
       volume = {788},
       number = {1},
          eid = {48},
        pages = {48},
          doi = {10.1088/0004-637X/788/1/48},
archivePrefix = {arXiv},
       eprint = {1310.2241},
 primaryClass = {astro-ph.HE},
       adsurl = {https://ui.adsabs.harvard.edu/abs/2014ApJ...788...48S}
}

@ARTICLE{2016MNRAS.463.3813H,
       author = {{Holoien}, T.~W.-S. and {Kochanek}, C.~S. and {Prieto}, J.~L. and {Grupe}, D. and {Chen}, Ping and {Godoy-Rivera}, D. and {Stanek}, K.~Z. and {Shappee}, B.~J. and {Dong}, Subo and {Brown}, J.~S. and {Basu}, U. and {Beacom}, J.~F. and {Bersier}, D. and {Brimacombe}, J. and {Carlson}, E.~K. and {Falco}, E. and {Johnston}, E. and {Madore}, B.~F. and {Pojmanski}, G. and {Seibert}, M.},
        title = "{ASASSN-15oi: a rapidly evolving, luminous tidal disruption event at 216 Mpc}",
      journal = {\mnras},
         year = 2016,
        month = dec,
       volume = {463},
       number = {4},
        pages = {3813-3828},
          doi = {10.1093/mnras/stw2272},
archivePrefix = {arXiv},
       eprint = {1602.01088},
 primaryClass = {astro-ph.HE},
       adsurl = {https://ui.adsabs.harvard.edu/abs/2016MNRAS.463.3813H}
}

@ARTICLE{2023RAA....23b5012L,
       author = {{Li}, Jie and {Wang}, Zhong-Xiang and {Zheng}, Dong and {Zhang}, Ju-Jia and {Zhu}, Li-Tao and {Chen}, Zhang-Yi},
        title = "{AT2021acak: a Candidate Tidal Disruption Event Found in the Zwicky Transient Facility Survey}",
      journal = {Research in Astronomy and Astrophysics},
         year = 2023,
        month = feb,
       volume = {23},
       number = {2},
          eid = {025012},
        pages = {025012},
          doi = {10.1088/1674-4527/acae6f},
archivePrefix = {arXiv},
       eprint = {2206.13148},
 primaryClass = {astro-ph.HE},
       adsurl = {https://ui.adsabs.harvard.edu/abs/2023RAA....23b5012L}
}

@ARTICLE{2020MNRAS.494.2538N,
       author = {{Neustadt}, J.~M.~M. and {Holoien}, T.~W.-S. and {Kochanek}, C.~S. and {Auchettl}, K. and {Brown}, J.~S. and {Shappee}, B.~J. and {Pogge}, R.~W. and {Dong}, Subo and {Stanek}, K.~Z. and {Tucker}, M.~A. and {Bose}, S. and {Chen}, Ping and {Ricci}, C. and {Vallely}, P.~J. and {Prieto}, J.~L. and {Thompson}, T.~A. and {Coulter}, D.~A. and {Drout}, M.~R. and {Foley}, R.~J. and {Kilpatrick}, C.~D. and {Piro}, A.~L. and {Rojas-Bravo}, C. and {Buckley}, D.~A.~H. and {Gromadzki}, M. and {Dimitriadis}, G. and {Siebert}, M.~R. and {Do}, A. and {Huber}, M.~E. and {Payne}, A.~V.},
        title = "{To TDE or not to TDE: the luminous transient ASASSN-18jd with TDE-like and AGN-like qualities}",
      journal = {\mnras},
         year = 2020,
        month = may,
       volume = {494},
       number = {2},
        pages = {2538-2560},
          doi = {10.1093/mnras/staa859},
archivePrefix = {arXiv},
       eprint = {1910.01142},
 primaryClass = {astro-ph.HE},
       adsurl = {https://ui.adsabs.harvard.edu/abs/2020MNRAS.494.2538N}
}

@ARTICLE{2021A&A...647A...9M,
       author = {{Malyali}, A. and {Rau}, A. and {Merloni}, A. and {Nandra}, K. and {Buchner}, J. and {Liu}, Z. and {Gezari}, S. and {Sollerman}, J. and {Shappee}, B. and {Trakhtenbrot}, B. and {Arcavi}, I. and {Ricci}, C. and {van Velzen}, S. and {Goobar}, A. and {Frederick}, S. and {Kawka}, A. and {Tartaglia}, L. and {Burke}, J. and {Hiramatsu}, D. and {Schramm}, M. and {van der Boom}, D. and {Anderson}, G. and {Miller-Jones}, J.~C.~A. and {Bellm}, E. and {Drake}, A. and {Duev}, D. and {Fremling}, C. and {Graham}, M. and {Masci}, F. and {Rusholme}, B. and {Soumagnac}, M. and {Walters}, R.},
        title = "{AT 2019avd: a novel addition to the diverse population of nuclear transients}",
      journal = {\aap},
         year = 2021,
        month = mar,
       volume = {647},
          eid = {A9},
        pages = {A9},
          doi = {10.1051/0004-6361/202039681},
archivePrefix = {arXiv},
       eprint = {2101.08760},
 primaryClass = {astro-ph.HE},
       adsurl = {https://ui.adsabs.harvard.edu/abs/2021A&A...647A...9M}
}

@INPROCEEDINGS{2024lsst.confE...4W,
       author = {{Wyrzykowski}, Lukasz},
        title = "{Power of many - BHTOM telescope network for time-domain astronomy}",
    booktitle = {What Was That? - Planning ESO Follow up for Transients, Variables, and Solar System Objects in the Era of LSST},
         year = 2024,
        month = jan,
          eid = {4},
        pages = {4},
          doi = {10.5281/zenodo.10571539},
       adsurl = {https://ui.adsabs.harvard.edu/abs/2024lsst.confE...4W}
}

@ARTICLE{2010AJ....140.1868W,
       author = {{Wright}, Edward L. and {Eisenhardt}, Peter R.~M. and {Mainzer}, Amy K. and {Ressler}, Michael E. and {Cutri}, Roc M. and {Jarrett}, Thomas and {Kirkpatrick}, J. Davy and {Padgett}, Deborah and {McMillan}, Robert S. and {Skrutskie}, Michael and {Stanford}, S.~A. and {Cohen}, Martin and {Walker}, Russell G. and {Mather}, John C. and {Leisawitz}, David and {Gautier}, III, Thomas N. and {McLean}, Ian and {Benford}, Dominic and {Lonsdale}, Carol J. and {Blain}, Andrew and {Mendez}, Bryan and {Irace}, William R. and {Duval}, Valerie and {Liu}, Fengchuan and {Royer}, Don and {Heinrichsen}, Ingolf and {Howard}, Joan and {Shannon}, Mark and {Kendall}, Martha and {Walsh}, Amy L. and {Larsen}, Mark and {Cardon}, Joel G. and {Schick}, Scott and {Schwalm}, Mark and {Abid}, Mohamed and {Fabinsky}, Beth and {Naes}, Larry and {Tsai}, Chao-Wei},
        title = "{The Wide-field Infrared Survey Explorer (WISE): Mission Description and Initial On-orbit Performance}",
      journal = {\aj},
         year = 2010,
        month = dec,
       volume = {140},
       number = {6},
        pages = {1868-1881},
          doi = {10.1088/0004-6256/140/6/1868},
archivePrefix = {arXiv},
       eprint = {1008.0031},
 primaryClass = {astro-ph.IM},
       adsurl = {https://ui.adsabs.harvard.edu/abs/2010AJ....140.1868W}
}

@ARTICLE{2014ApJ...792...30M,
       author = {{Mainzer}, A. and {Bauer}, J. and {Cutri}, R.~M. and {Grav}, T. and {Masiero}, J. and {Beck}, R. and {Clarkson}, P. and {Conrow}, T. and {Dailey}, J. and {Eisenhardt}, P. and {Fabinsky}, B. and {Fajardo-Acosta}, S. and {Fowler}, J. and {Gelino}, C. and {Grillmair}, C. and {Heinrichsen}, I. and {Kendall}, M. and {Kirkpatrick}, J. Davy and {Liu}, F. and {Masci}, F. and {McCallon}, H. and {Nugent}, C.~R. and {Papin}, M. and {Rice}, E. and {Royer}, D. and {Ryan}, T. and {Sevilla}, P. and {Sonnett}, S. and {Stevenson}, R. and {Thompson}, D.~B. and {Wheelock}, S. and {Wiemer}, D. and {Wittman}, M. and {Wright}, E. and {Yan}, L.},
        title = "{Initial Performance of the NEOWISE Reactivation Mission}",
      journal = {\apj},
         year = 2014,
        month = sep,
       volume = {792},
       number = {1},
          eid = {30},
        pages = {30},
          doi = {10.1088/0004-637X/792/1/30},
archivePrefix = {arXiv},
       eprint = {1406.6025},
 primaryClass = {astro-ph.EP},
       adsurl = {https://ui.adsabs.harvard.edu/abs/2014ApJ...792...30M}
}

@ARTICLE{2021NatAs...5..510S,
       author = {{Stein}, Robert and {van Velzen}, Sjoert and {Kowalski}, Marek and {Franckowiak}, Anna and {Gezari}, Suvi and {Miller-Jones}, James C.~A. and {Frederick}, Sara and {Sfaradi}, Itai and {Bietenholz}, Michael F. and {Horesh}, Assaf and {Fender}, Rob and {Garrappa}, Simone and {Ahumada}, Tom{\'a}s and {Andreoni}, Igor and {Belicki}, Justin and {Bellm}, Eric C. and {B{\"o}ttcher}, Markus and {Brinnel}, Valery and {Burruss}, Rick and {Cenko}, S. Bradley and {Coughlin}, Michael W. and {Cunningham}, Virginia and {Drake}, Andrew and {Farrar}, Glennys R. and {Feeney}, Michael and {Foley}, Ryan J. and {Gal-Yam}, Avishay and {Golkhou}, V. Zach and {Goobar}, Ariel and {Graham}, Matthew J. and {Hammerstein}, Erica and {Helou}, George and {Hung}, Tiara and {Kasliwal}, Mansi M. and {Kilpatrick}, Charles D. and {Kong}, Albert K.~H. and {Kupfer}, Thomas and {Laher}, Russ R. and {Mahabal}, Ashish A. and {Masci}, Frank J. and {Necker}, Jannis and {Nordin}, Jakob and {Perley}, Daniel A. and {Rigault}, Mickael and {Reusch}, Simeon and {Rodriguez}, Hector and {Rojas-Bravo}, C{\'e}sar and {Rusholme}, Ben and {Shupe}, David L. and {Singer}, Leo P. and {Sollerman}, Jesper and {Soumagnac}, Maayane T. and {Stern}, Daniel and {Taggart}, Kirsty and {van Santen}, Jakob and {Ward}, Charlotte and {Woudt}, Patrick and {Yao}, Yuhan},
        title = "{A tidal disruption event coincident with a high-energy neutrino}",
      journal = {Nature Astronomy},
         year = 2021,
        month = feb,
       volume = {5},
        pages = {510-518},
          doi = {10.1038/s41550-020-01295-8},
archivePrefix = {arXiv},
       eprint = {2005.05340},
 primaryClass = {astro-ph.HE},
       adsurl = {https://ui.adsabs.harvard.edu/abs/2021NatAs...5..510S}
}

@ARTICLE{2026Evans_DR4phot,
       author = {{Evans}, D.~W. and {Riello}, M. and {Burgess}, P. and {De Angeli}, F.},
        title = "{Gaia Data Release 4: Photometric calibrations and catalogue}",
      journal = {\aap},
         year = 2026,
         note = {in prep.}
}

\begin{appendix}
\section{Light curves, spectra and astrometry of the individual flares}
\label{app:objects}

\begin{figure*}
\centering
\includegraphics[width=17cm]{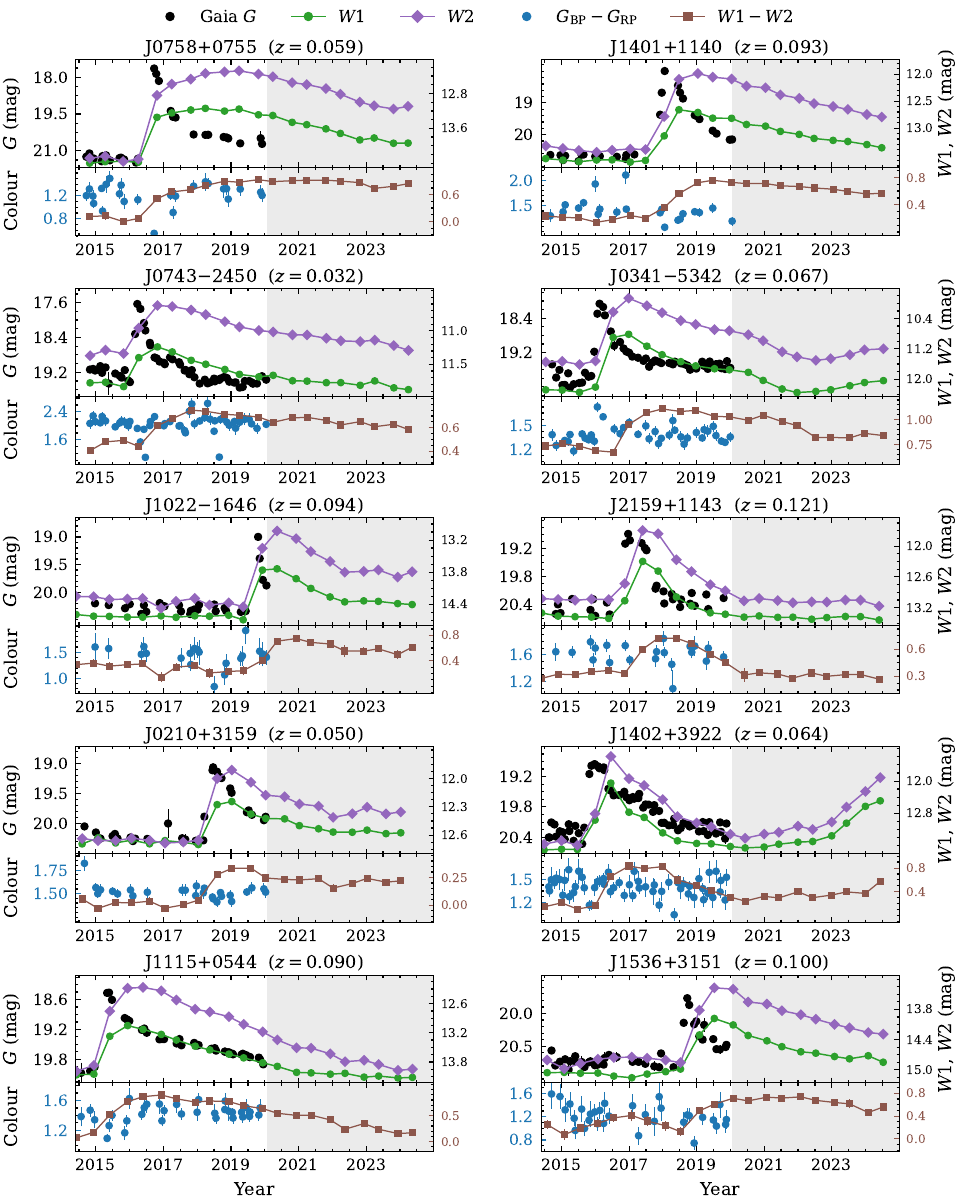}
\caption{\gaia\ DR4 light curves of the infrared-selected nuclear flares. For each object, the upper panel shows the $G$-band magnitude of the nuclear source (black) and, on the right axis, the AllWISE and NEOWISE-R $W1$ and $W2$ magnitudes. The lower panel shows the observed $\gbp-\grp$ colour of the nuclear source (left axis) and the $W1-W2$ colour (right axis). The shaded regions mark the period after the end of the DR4 time span. The first ten infrared-selected flares of Table~\ref{tab:flares} are shown.}
\label{fig:app_lc}
\end{figure*}

\begin{figure*}
\centering
\includegraphics[width=17cm]{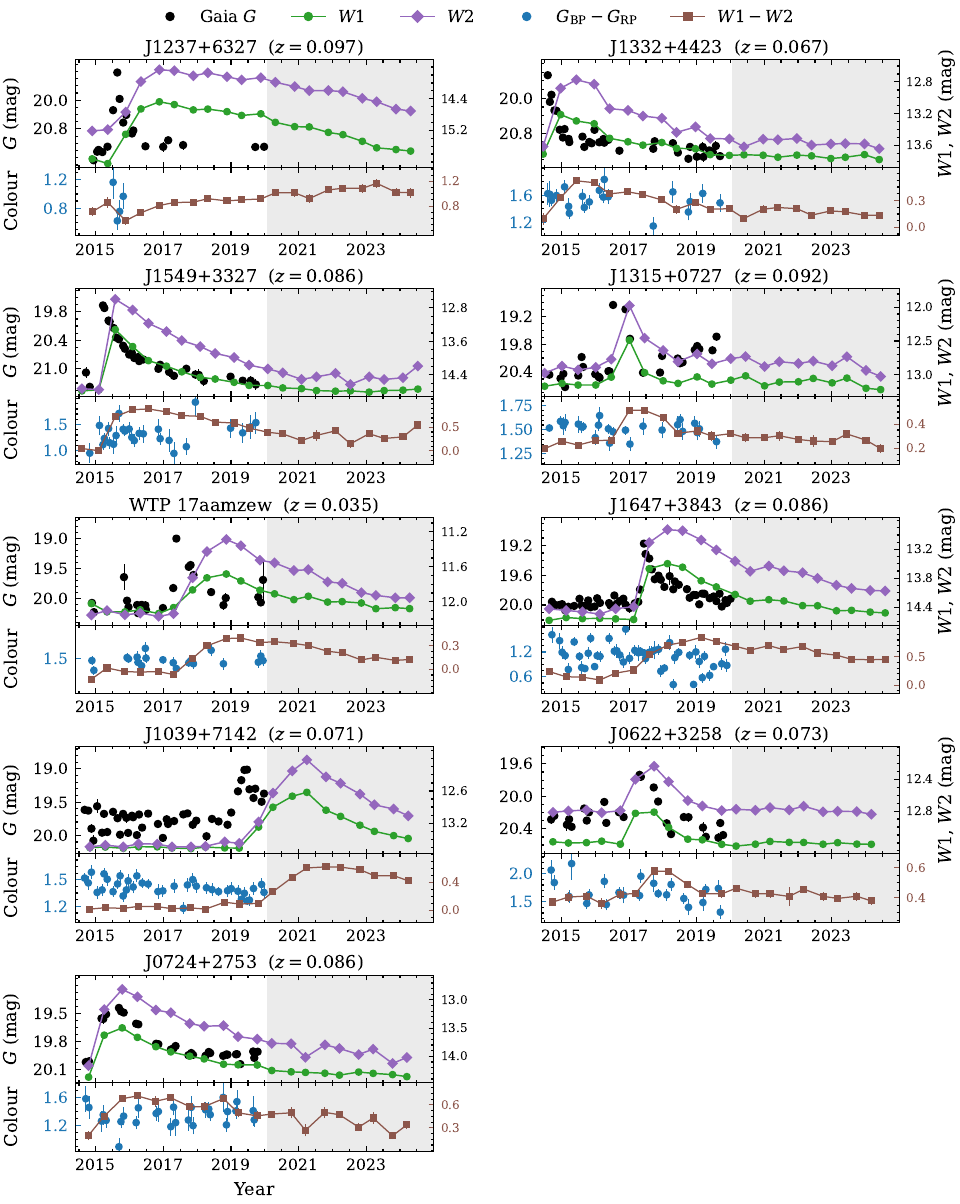}
\caption{Same as Fig.~\ref{fig:app_lc} for the remaining nine infrared-selected flares of Table~\ref{tab:flares}.}
\label{fig:app_lc2}
\end{figure*}

\begin{figure*}
\centering
\includegraphics[width=17cm]{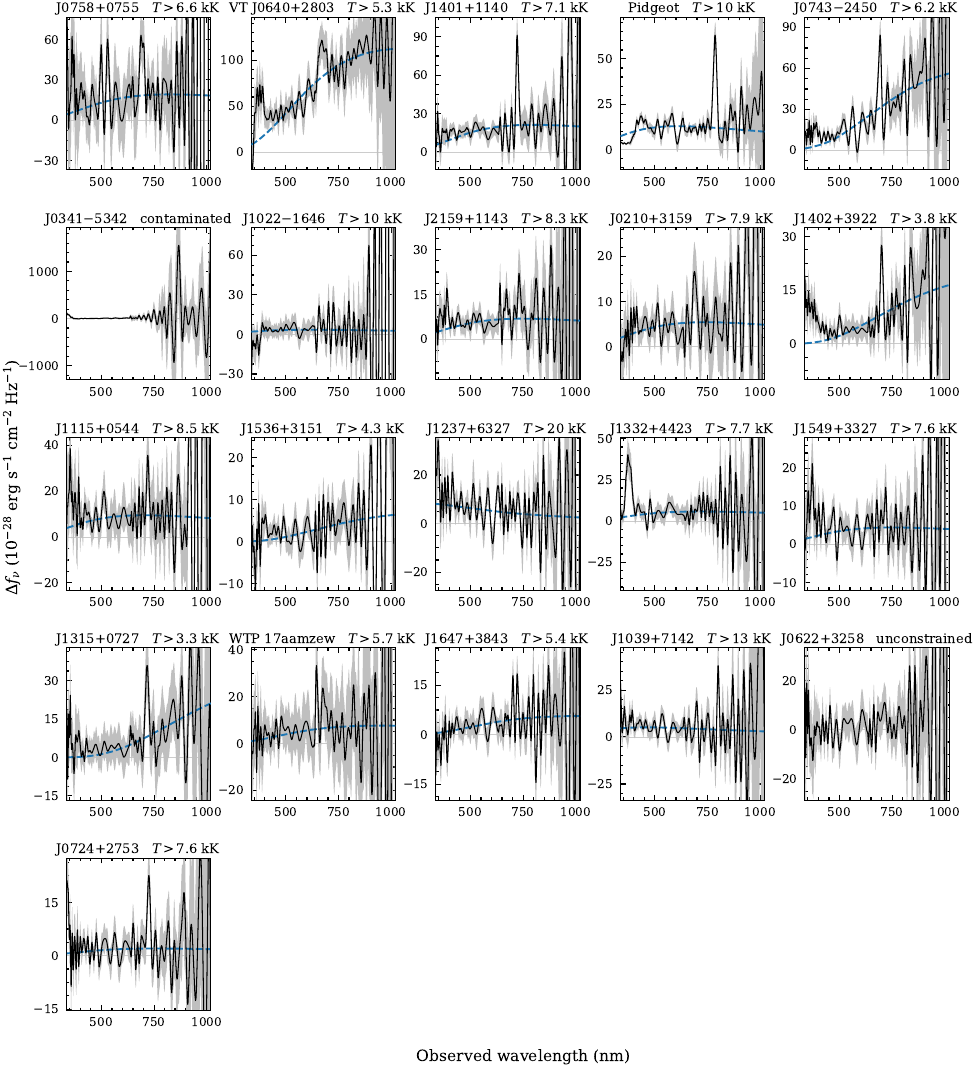}
\caption{Flare spectra of the 21 flares from the forward model of the \gaia\ DR4 epoch BP/RP spectra at peak brightness (black line, with the $1\sigma$ uncertainty in grey), with the reddened and redshifted blackbody at the 90\% lower limit on the temperature (dashed). The temperature limit is given above each panel. The BP/RP windows of J0341$-$5342 are contaminated by neighbouring sources, and no fit is given.}
\label{fig:app_xp}
\end{figure*}

\begin{figure*}
\centering
\includegraphics[width=17cm]{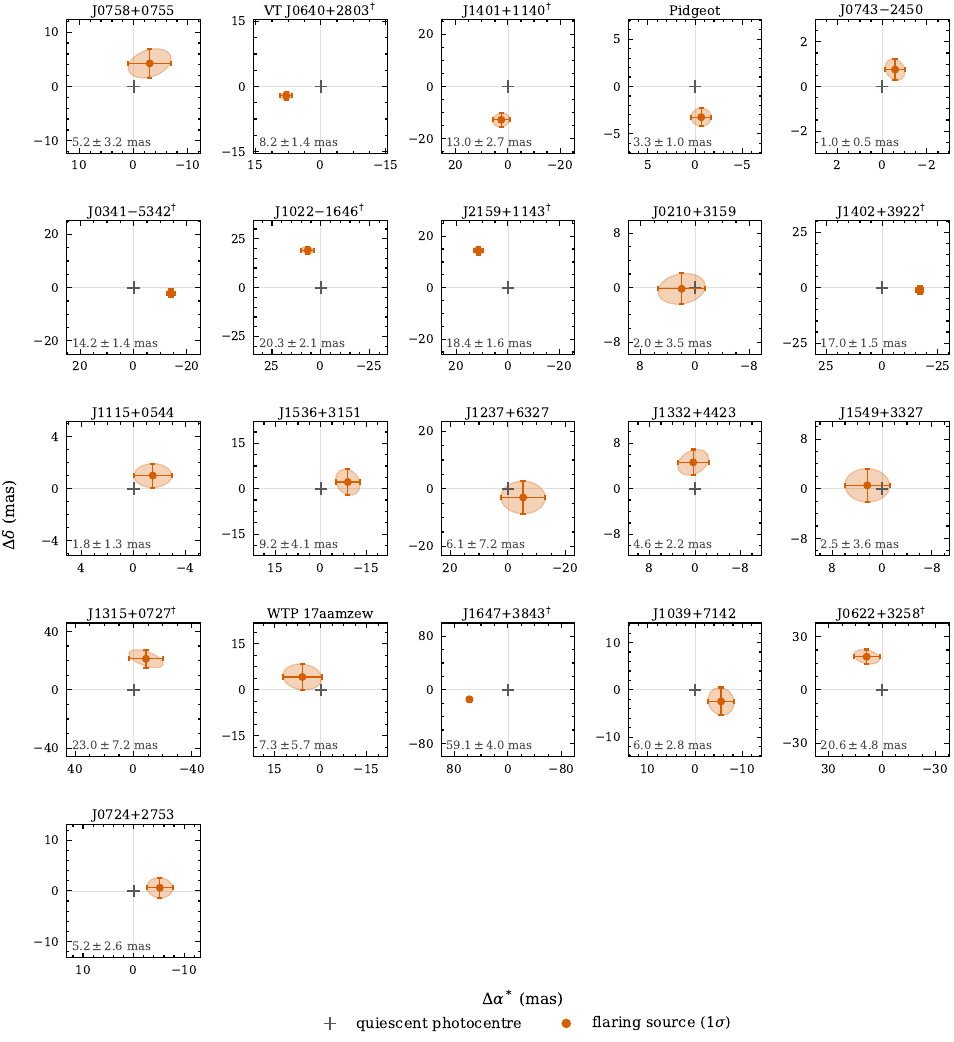}
\caption{Positions of the flaring sources of the 21 flares relative to the quiescent photocentre of the nucleus (cross), from the fit to the epoch along-scan astrometry. Error bars and ellipses are $1\sigma$, and east is to the left. The offset and its uncertainty are given in each panel, and $^{\dagger}$ marks offsets that differ from zero at more than $3\sigma$.}
\label{fig:app_astro}
\end{figure*}

Figures~\ref{fig:app_lc} to \ref{fig:app_astro} present the flares listed in Table~\ref{tab:flares}, in the same order. Figures~\ref{fig:app_lc} and \ref{fig:app_lc2} show the \gaia\ $G$-band light curve of each nucleus together with the AllWISE and NEOWISE-R $W1$ and $W2$ light curves, the observed $\gbp-\grp$ colour and the $W1-W2$ colour for the 19 infrared-selected flares; the light curves of VT\,J0640+2803 and Pidgeot are shown in Figs.~\ref{fig:vt0640} and \ref{fig:pidgeot}. Figure~\ref{fig:app_xp} shows the flare spectra from the forward model of the epoch BP/RP spectra (Sect.~\ref{sec:colmeth}), sampled at 1\,nm between 336 and 1020\,nm, with the blackbody at the 90\% lower limit on the temperature. Samples within 20\,nm of redshifted H$\alpha$ were excluded from the fits, as were samples outside 400-950\,nm, where the uncertainties of the flare spectra increase steeply. The small-scale oscillations of the spectra are correlated between neighbouring samples and are consistent with the uncertainty bands. Figure~\ref{fig:app_astro} shows the position of each flaring source relative to the quiescent photocentre from the fit of Sect.~\ref{sec:methods}, with the offsets listed in Table~\ref{tab:flares}. The offset of J1315+0727 is constrained by only three transits, because DR4 contains no epoch astrometry for its visit of 2016 November.

\end{appendix}

\end{document}